\documentclass[review]{elsarticle}
\usepackage[top=2.0cm, bottom=2.2cm, left=1.8cm, right=1.8cm]{geometry}
\usepackage{setspace} 
\usepackage{url}
\usepackage{graphicx}
\usepackage{array}
\usepackage{tikz}
\usetikzlibrary{shapes.geometric,matrix,shapes,arrows,positioning,chains,decorations.markings,calc}
\usepackage{setspace}
\usepackage[utf8]{inputenc}
\usepackage{multirow}
\usepackage{amsmath}
\usepackage{amssymb}
\usepackage{booktabs}
\usepackage{xcolor}
\newcommand{\rev}[1]{#1}
\newcommand{\red}[1]{#1}
\newenvironment{revblock}{}{}
\newcommand{\rtwo}[1]{{\leavevmode\color{black}\relax#1}}
\newenvironment{rtwoblock}{\color{black}}{} 
\newcommand{\rthree}[1]{{\color{black}\relax#1}}

\begin{document}

	\begin{frontmatter}

		\title{A Physically Consistent \rev{Gradient-Boosted} Surrogate for Adequacy Assessment in Wind-Integrated Power Systems with Battery Storage}
		\author[a]{Samita Rani Pani}
		\address[a]{School of Electrical Engineering, KIIT Deemed to be
			University, Bhubaneswar, Odisha--751024, India}
		\author[b]{Pallav Kumar Bera\corref{cor1}}
		\cortext[cor1]{Corresponding author}
		\ead{pallav.bera@wku.edu}	
		\address[b]{School of Engineering and Applied Sciences,
			Western Kentucky University, Bowling Green, KY--42101, USA}
		
		\begin{abstract}
		
			Large-scale probabilistic adequacy studies, particularly chronological simulations, are computationally costly, which motivates machine-learning surrogates that predict loss-of-load hours~(LOLH), loss-of-load expectation~(LOLE) and expected energy not supplied~(EENS) rapidly. This paper trains gradient-boosted surrogates on 10000 stochastically generated scenarios sampled around the adequacy standard, each combining a 32-unit conventional fleet, a Weibull-distributed wind resource and a battery energy storage system (BESS). Every scenario is evaluated with the capacity outage probability table (COPT) without storage and under three load-based dispatch rules (greedy, risk-aware, daily foresight), and its wind features are kept parametrically consistent with the COPT; 4000 further scenarios are simulated chronologically under outage-aware dispatch, which discharges the battery only into realised shortfalls. On 2000 independent test scenarios, XGBoost reaches a coefficient of determination of 0.990--0.995 and a median error of 5--8\%, and classifies compliance with the 3\,h/yr and 0.1\,day/yr standards with a balanced accuracy of 97--99\%; on 1000 chronological test scenarios it reaches 0.977--0.982 and 15--17\%. LightGBM performs equally well, and CatBoost reduces the error by a further 8--10\%. Near the standard, the same 50--600\,MW battery reduces LOLH by 4\%, 21\%, 44\% and 71\% under the four rules, and its features carry 1--18\% of the SHapley Additive exPlanations (SHAP) attribution, consistent with exact COPT sensitivities. The models also perform well under different wind conditions, but
			retraining is needed when the generator fleet or load pattern changes significantly. Overall, this study
			provides a fast and accurate method for assessing power system reliability and shows the importance of
			battery operating strategies in systems with high wind power.
			
		\end{abstract}

	\end{frontmatter}
{\renewcommand{\thefootnote}{}%
	\footnotetext{This article has been accepted for publication in
		\emph{Electric Power Systems Research}.}}
	\section{Introduction}
	\label{sec:intro}

	\rtwo{Recent supply shortfalls show that generation adequacy remains a live problem: the rotating outages in California during the August~2020 heat wave~\cite{caiso2021rootcause}, the loss of load of about 20\,GW in Texas in February~2021 during Winter Storm Uri~\cite{ferc2021uri}, and the firm load shed in the south-eastern United States during Winter Storm Elliott in December~2022~\cite{ferc2023elliott} were all caused by available capacity falling short of demand, through correlated generator outages, low variable output and high load. Generation adequacy, the subject of this article, is the planning question of whether enough capacity is available when outages and variable resources are accounted for.}
	
	The accelerating integration of wind power is reshaping the
	reliability landscape: while wind reduces mean adequacy risk,
	its intermittency introduces stochastic supply--demand
	interactions that undermine deterministic reserve-margin
	frameworks~\red{\cite{karki2006,esig2024}}.
	Quantifying these effects requires \rtwo{probabilistic methods such as the capacity outage probability table (COPT), which evaluates}
	bulk adequacy indices by \rev{combining} the
	generation availability distribution with \rev{an hourly load model, without regard to the order of the hours}~\cite{billinton1996}.
	Wind integration \rthree{adds to the computational burden}: the wind farm COPT must
	be reconstructed and convolved with the conventional fleet COPT
	for every combination of turbine count, Weibull resource
	parameters, and load~\red{\rthree{\cite{karki2006,billinton1996}}}.
	As scenario spaces expand to encompass wind uncertainty and large-scale sensitivity analyses, repeated \rev{adequacy evaluations become costly, particularly when chronological simulation is needed}, motivating machine learning \rtwo{(ML)} surrogate models that can predict \rev{the indices} at inference time in microseconds~\cite{priesmann2024,sharifnia2022}.

	\rev{\red{In North America, the widely used} ``one day in ten years'' criterion is \red{commonly implemented as} a \rtwo{loss-of-load expectation (LOLE)} of 0.1\,day/yr, summed over daily peak hours\red{; ReliabilityFirst codifies it in its regional standard BAL-502-RF-03}~\cite{nerc_bal502}\red{.} European standards limit the sum of hourly loss-of-load probabilities \red{(LOLE in hours per year in European usage, \rtwo{loss-of-load hours (LOLH)} in North America)} to 3\,h/yr in Great Britain \rtwo{and Belgium~\cite{desnz2023}}, and in Ireland to \red{3\,h/yr, which replaced the earlier 8\,h/yr}~\rtwo{\cite{desnz2023,eirgrid2026airaa}}. The two indices are not interchangeable~\cite{stephen2022lole}; this paper computes both\rtwo{, together with the expected energy not supplied (EENS)}.}

	The growing deployment of \rtwo{battery energy storage systems (BESS)} introduces a further dimension:
	storage shifts load temporally, reducing peak demand seen by
	the generation fleet and altering the capacity margin governing
	\rev{the adequacy indices}.
	Capturing this effect requires parameterising storage rated
	power, energy capacity\rthree{ and efficiency as model inputs and accounting for the dispatch},
	raising the question of how much predictive weight these
	parameters carry relative to established adequacy
	drivers~\cite{esig2024}.
	\rev{The answer depends on the dispatch: adequacy studies use assumptions ranging from load-based schedules to policies that discharge only into realised shortfalls, and these change the assessed contribution of storage~\cite{stephen2022storage,gonzato2023,avdijaj2024}. Great Britain computes storage de-rating factors with EENS-minimising dispatch~\cite{evans2019}\rtwo{,} which cannot be represented in a COPT.} \rtwo{The energy available for charging matters as well. Storage may be charged from intermittent local sources, such as the regenerative braking energy of electric trains, which Zhang \textit{et al.}~\cite{zhang2022regen} modelled for electric multiple units passing long downhill sections; in an adequacy study, such a source enters as a constraint on the energy available for charging, which the dispatch rules of this paper represent through the efficiency and the load headroom below a risk threshold.}

	\subsection{Literature Review}
	\label{subsec:litreview}

	The foundational COPT methodology was established by Billinton and Allan~\cite{billinton1996} and extended to wind farm
	modelling by Karki~\textit{et al.}~\cite{karki2006}, whose simplified multi-state wind power model remains widely used\rev{. The contribution of storage has been estimated by chronological simulation with EENS-minimising dispatch~\cite{evans2019}. Stephen~\textit{et al.}~\cite{stephen2022storage}, Gonzato~\textit{et al.}~\cite{gonzato2023} and Avdijaj~\textit{et al.}~\cite{avdijaj2024} compared several storage dispatch strategies on fixed systems. In~\cite{gonzato2023}, LOLE varied between about 2 and 6\,h/yr \red{at equal EENS,} and capacity credits by up to 30\%\red{, depending on the strategy and on how the capacity credit is calculated}}. \rtwo{Qi~\textit{et al.}~\cite{qi2025} showed on a modified IEEE \rthree{Reliability Test System (RTS-79)} that the capacity credit of storage that also serves an energy market depends on its coordinated dispatch, increasing with strategic capacity withholding and decreasing with the decision-dependent uncertainty of its availability, and Dratsas~\textit{et al.}~\cite{dratsas2025} showed that the capacity credit of storage varies with the adequacy of the system to which it is added. Both results imply that the adequacy value of storage should be reported together with its dispatch and with the adequacy level of the system; Section~\ref{subsec:physical} reports it in this way for 4000 systems.} These methods are physically rigorous but computationally expensive, particularly for large chronological studies~\cite{priesmann2024,
		tillmanns2026review}.

	ML has been applied extensively to reliability classification\rtwo{, for example with} graph neural networks (GNN) \rtwo{that predict the} binary failure status (fail/operational) of individual buses and branches simultaneously after \rthree{a cascading failure} has stabilised~\cite{bhaila2024}\rtwo{;} spectral/topological metrics \rtwo{have also been used} for vulnerability assessment~\cite{pani2024segan,pani2024piicon,PANI2026}. \rev{Zhang}~\textit{et al.}~\cite{zhang2025shap} applied random-forest (RF) regression with \rthree{SHapley Additive exPlanations (SHAP)}~\cite{lundberg2017,lundberg2020} to attribute load-curtailment risk to individual \rthree{generators and} transmission lines, but addressed a fixed deterministic contingency set without storage parameterisation or out-of-distribution validation. Regression of continuous bulk adequacy indices (LOLE and EENS) has received substantially less attention. Sharifnia and Tindemans~\cite{sharifnia2024} proposed a bootstrap-based validation test for confidence intervals derived from \rthree{multilevel} Monte Carlo (MLMC) adequacy studies\rev{. In earlier work~\cite{sharifnia2022} they used \red{histogram} gradient-boosting (GB) and support-vector surrogates inside \rthree{an} MLMC estimator for a Great Britain system with 27 storage units, and Zhang and Tindemans~\cite{zhang2025mlmc} trained RF surrogates by active learning for a single-node system with wind, thermal and storage. In both, storage follows one EENS-minimising policy and the surrogate serves the estimator for one system, without feature attribution or comparison of dispatch rules.}
	Yarramsetty~\textit{et al.}~\cite{yarramsetty2025} \rev{reviewed ML for composite (generation and transmission) reliability, noting convolutional networks and naming enhanced hybrid ML strategies as a research gap}.
	SHAP \rtwo{has also} been applied to power
	systems for interpretability \cite{PANI2026}\rtwo{, for example of load-forecasting models}~\cite{lee2023shap}.
	Priesmann~\textit{et al.}~\cite{priesmann2024} \rev{identified metamodelling of probabilistic adequacy models and AI-based forecasts of storage dispatch as promising fields that are not yet sufficiently covered.}

	Table~\ref{tab:litcomp} compares this work with the most closely related studies across method, task type, reliability target, dataset size, and four capability dimensions: physical consistency, BESS parameterisation, \rev{robust attribution}, and out-of-distribution generalisation testing.

	\begin{table}[htbp]
		\centering
		\caption{\rtwo{Comparison of selected power-system reliability studies and machine-learning approaches.}
			$\checkmark$~=~addressed;
			$\circ$~=~partially;
			$\times$~=~not addressed.}
		\label{tab:litcomp}
		\resizebox{\textwidth}{!}{%
			\begin{tabular}{@{}l c p{3.6cm} p{2.9cm} p{2.8cm} p{0.8cm} p{0.8cm} p{0.8cm} p{0.8cm} p{0.75cm}@{}}
				\toprule
				\textbf{Study} & \textbf{Yr} & \textbf{Method} &
				\textbf{Task} & \textbf{Target} & \textbf{$N$} &
				\textbf{Phys.} & \textbf{BESS} & \rev{\textbf{Attr.}} & \textbf{OOD} \\
				\midrule
				Karki \textit{et al.}~\cite{karki2006}
				& 2006 & Analytical COPT & Reliability eval. & LOLE & --- & \red{n/a} & $\times$ & $\times$ & $\times$ \\[2pt]
				\rev{Sharifnia \& Tindemans~\cite{sharifnia2022}}
				& \rev{2022} & \rev{MLMC + GB and SVR surrogates} & \rev{Estimation} & \rev{LOLE, EENS} & \rev{5\,k days} & \rev{$\checkmark$} & \rev{$\checkmark$} & \rev{$\times$} & \rev{$\times$} \\[2pt]
				\rev{Gonzato \textit{et al.}~\cite{gonzato2023}}
				& \rev{2023} & \rev{Simulation, five storage strategies} & \rev{Adequacy, capacity credit} & \rev{LOLE, EENS} & \rev{---} & \red{n/a} & \rev{$\checkmark$} & \rev{$\times$} & \rev{$\times$} \\[2pt]
				Pani \textit{et al.}~\cite{pani2024segan}
				& 2024 & Spectral graph metrics + cascading index + PEM & Vulnerability ranking & Line vulnerability (N-1, N-k) & Fixed & $\circ$ & $\times$ & $\times$ & $\times$ \\[2pt]
				Bhaila \red{\& Wu}~\cite{bhaila2024}
				& 2024 & Node and Edge Attributed GNN & Classification & Bus/branch failure status & 5\,k & $\circ$ & $\times$ & $\times$ & $\times$ \\[2pt]
				Sharifnia \red{\& Tindemans}~\cite{sharifnia2024}
				& 2024 & Monte Carlo\rthree{ +} bootstrap CI validation & Uncertainty quantification & LOLE, EENS & 800 runs & $\checkmark$ & \rev{$\circ$} & $\times$ & $\times$ \\[2pt]
				Priesmann \textit{et al.}~\cite{priesmann2024}
				& 2024 & Survey & Review & Gen.\ adequacy & --- & --- & $\circ$ & $\times$ & --- \\[2pt]
				\rtwo{Dratsas \textit{et al.}~\cite{dratsas2025}} & \rtwo{2025} & \rtwo{Probabilistic adequacy assessment} & \rtwo{Storage capacity credit} & \rtwo{Capacity credit} & \rtwo{---} & \rtwo{n/a} & \rtwo{$\checkmark$} & \rtwo{$\times$} & \rtwo{$\times$} \\[2pt]
				\rtwo{Qi \textit{et al.}~\cite{qi2025}} & \rtwo{2025} & \rtwo{Coordinated dispatch, chance constraints} & \rtwo{Storage capacity credit} & \rtwo{Capacity credit} & \rtwo{---} & \rtwo{n/a} & \rtwo{$\checkmark$} & \rtwo{$\times$} & \rtwo{$\times$} \\[2pt]
				Yarramsetty \textit{et al.}~\cite{yarramsetty2025}
				& 2025 & Survey & Review & \rev{Composite} rel.\ indices & --- & --- & $\circ$ & $\times$ & --- \\[2pt]
				\rev{Zhang} \textit{et al.}~\cite{zhang2025shap}
				& 2025 & RF+SHAP & Regression & Load curtail. & Fixed & $\times$ & $\times$ & \rev{$\circ$} & $\times$ \\[2pt]
				\rev{Zhang \& Tindemans~\cite{zhang2025mlmc}}
				& \rev{2025} & \rev{MLMC + RF surrogates} & \rev{Estimation} & \rev{LOLE, EENS} & \rev{---} & \rev{$\checkmark$} & \rev{$\checkmark$} & \rev{$\times$} & \rev{$\times$} \\[2pt]
				\midrule
				\textbf{This work} & \rev{\textbf{2026}} & \rev{\textbf{Gradient boosting}}
				& \textbf{Regression} & \rev{\textbf{LOLH, LOLE, EENS}}
				& \textbf{10\,k} & $\boldsymbol{\checkmark}$ & $\boldsymbol{\checkmark}$
				& $\boldsymbol{\checkmark}$ & \rev{$\boldsymbol{\circ}$} \\
				\bottomrule
			\end{tabular}%
		}
		\smallskip\noindent\footnotesize
		\textit{Phys.}~=~parametric consistency between Weibull parameters, COPT probabilities, and feature vector. \textit{BESS}~=~storage. \rev{\textit{Attr.}~=~feature attribution checked for robustness.} \rev{$N$: simulated samples.} \red{n/a~= no ML model.} \textit{OOD}~=~tested on out-of-distribution dataset without retraining.  PEM~=~point estimate method.
	
	\end{table}

	\subsection{Research Gaps and Contributions}
	\label{subsec:gaps}

	Three specific gaps motivate this work.

	\medskip\noindent
	$\scriptstyle\blacksquare$~\textbf{Physical consistency.}
	\rev{If an ML adequacy dataset samples} the wind capacity factor
	independently of the Weibull parameters that determine COPT
	state probabilities, \rev{the result is} a systematic feature--label
	mismatch that \red{can distort the feature attribution and, in drought scenarios, the accuracy (Section~\ref{subsec:consistency})}.

	\medskip\noindent
	$\scriptstyle\blacksquare$~\textbf{\rev{Dispatch-dependent indices across a scenario space.}}
	\rev{Simulation studies compare storage dispatch rules for fixed systems~\cite{stephen2022storage,gonzato2023,avdijaj2024}, and existing surrogates with storage are trained for one system and one policy~\cite{sharifnia2022,zhang2025mlmc}. A surrogate that learns the indices under several dispatch rules across many system configurations, and quantifies how much the storage parameters matter for each rule, has not been reported.}

	\medskip\noindent
	$\scriptstyle\blacksquare$~\textbf{SHAP as a \rev{consistency check}.}
	Existing \rthree{power-system} applications of SHAP report which
	features a model uses\rev{, rarely with confidence intervals or dependence-aware definitions}.
	This paper uses SHAP to verify whether the learned
	feature hierarchy agrees with \rev{adequacy theory, and checks it against the exact sensitivities of the COPT model}.

	\medskip\noindent
	\rtwo{The novelty of this paper does not lie in a new learning algorithm. GB is used deliberately: it is accurate on tabular data, trains in seconds and, like other tree ensembles, admits exact Shapley values. The novelty lies in what the surrogate is trained on and in how its output is checked against the physics: a dataset whose features cannot contradict its labels, paired targets that isolate what storage adds under four dispatch rules, and attributions and dispatch assumptions checked against exact sensitivities and chronological simulation.} This paper makes five contributions:
	\begin{enumerate}
		\item A 10000-scenario stochastic dataset with integrated
		BESS, enforcing strict parametric consistency between
		the wind Weibull model, COPT state probabilities, and
		all stored features\rev{, in which every scenario is evaluated without storage and under three load-based dispatch rules, and 4000 \rtwo{further} scenarios are simulated chronologically}\rtwo{ (Section~\ref{sec:dataset}); a controlled ablation quantifies what an inconsistent feature set costs (Section~\ref{subsec:consistency})}.
		\item \rev{Gradient-boosted surrogates of LOLH, \rtwo{daily-peak} LOLE and EENS with $R^2$ of 0.990--0.995 and a median error of 5--8\%, with errors reported near the standard, compliance decisions under three standards and a comparison with seven alternative models\rtwo{ (Section~\ref{subsec:perf})}.}
		\item \rev{Group Shapley attribution with \rtwo{physically consistent coalitions and} retraining-bootstrap intervals, checked against exact finite-difference sensitivities of the COPT model\rtwo{ (Section~\ref{subsec:shap_results})}.}
		\item \rev{A quantification of the storage contribution by dispatch rule and adequacy level, in the indices themselves and in the surrogate\rtwo{: near the standard the same battery reduces LOLH by 4\% to 71\% depending on the rule, so that a COPT study with a load-based rule credits it with 6--62\% of the reduction it achieves under outage-aware dispatch (Sections~\ref{subsec:physical} and~\ref{subsec:bess_results})}.}
		\item \rev{Generalisation tests on shifted wind conditions, wind extrapolation, a different fleet, a different load shape and an external system\rtwo{, which show where a trained surrogate can be reused and where it must be retrained (Sections~\ref{subsec:gen_bessfree} and~\ref{subsec:gen_results})}.}
	\end{enumerate}

	\section{Dataset and System Model}
	\label{sec:dataset}
	
	\subsection{Generation and Overview}
	
	\begin{revblock}
		Figure~\ref{fig:framework} summarises the framework. Datasets are generated using MATLAB Monte Carlo simulation. Each scenario draws a load level, a wind resource, a wind fleet, a set of retired conventional units and a BESS, and builds the combined COPT of conventional and wind generation. LOLH, LOLE and EENS are then computed four times against the same COPT: once without storage, and once for each of the three load-based dispatch rules of Section~\ref{subsec:bess}. Within one scenario, the four evaluations use the same system. They differ only in the net load that the generation fleet has to supply. This means the paired targets show only what storage adds to adequacy. Each scenario also draws its random numbers in the same fixed order, so there is no need to match separate random streams. For the chronological datasets, each scenario is also simulated hour by hour (Section~\ref{subsec:smc}).
		
		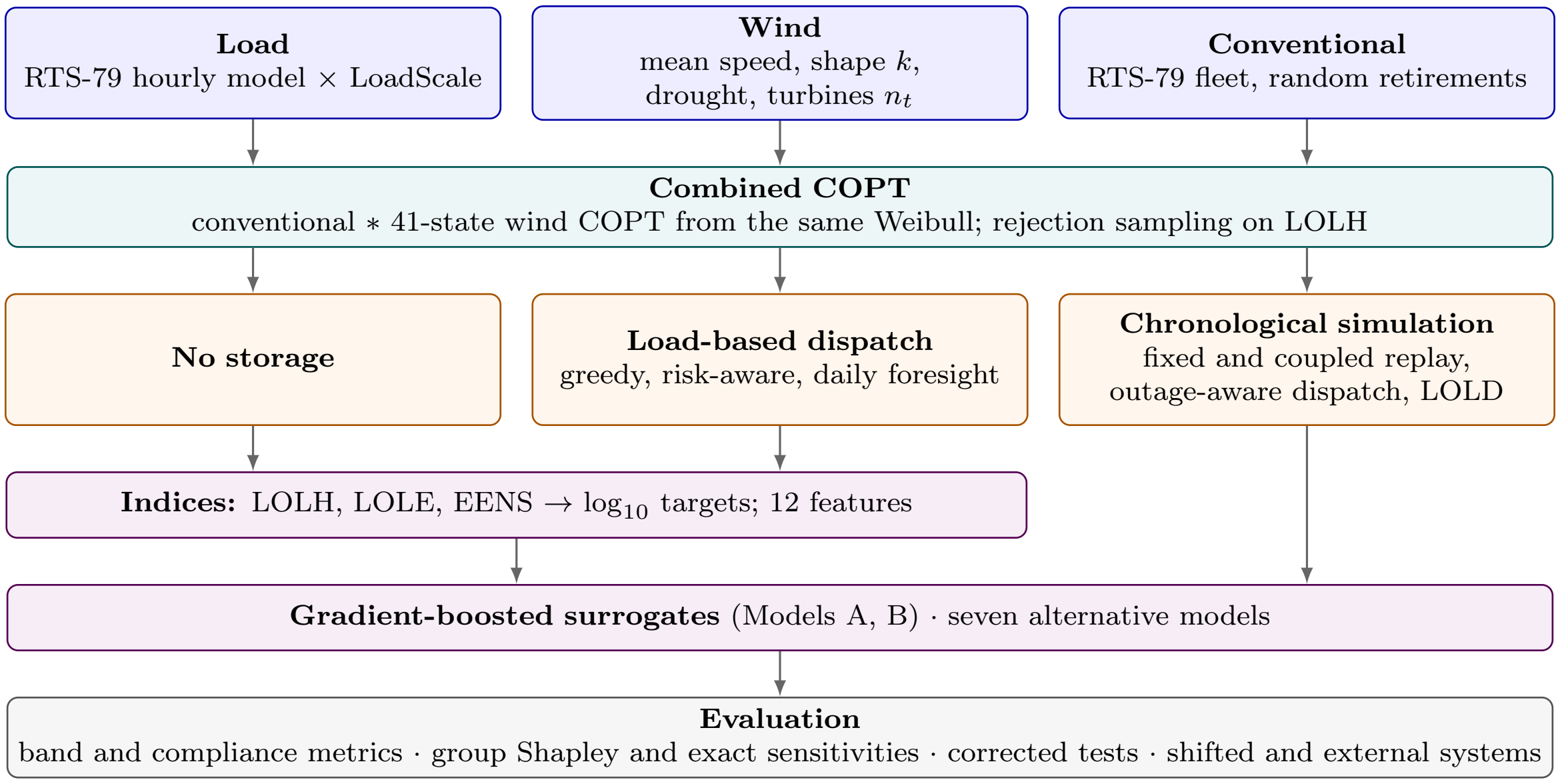
\begin{figure}[htbp]
			\centering
			\begin{revblock}
				\begin{tikzpicture}[
					font=\footnotesize,
					node distance=4.5mm and 3mm,
					box/.style={draw=#1!65!black, fill=#1!7, line width=0.5pt,
						rounded corners=3pt, align=center, inner sep=3pt,
						minimum height=11mm, text width=4.7cm},
					box/.default=blue,
					wide/.style={box=#1, text width=15.12cm, minimum height=6.5mm},
					arr/.style={-latex, draw=black!60, line width=0.6pt}]
					\node[box] (wind) {\textbf{Wind}\\ mean speed, shape $k$, drought, turbines $n_t$};
					\node[box, left=of wind] (load) {\textbf{Load}\\ RTS-79 hourly model $\times$ LoadScale};
					\node[box, right=of wind] (conv) {\textbf{Conventional}\\ RTS-79 fleet, random retirements};
					\node[wide=teal, below=of wind] (copt) {\textbf{Combined COPT}\\ conventional $\ast$ 41-state wind COPT from the same Weibull; rejection sampling on LOLH};
					\node[box=orange, minimum height=13mm, below=of copt] (disp) {\textbf{Load-based dispatch}\\ greedy, risk-aware, daily foresight};
					\node[box=orange, minimum height=13mm, left=of disp] (ns) {\textbf{No storage}};
					\node[box=orange, minimum height=13mm, right=of disp] (smc) {\textbf{Chronological simulation}\\ \rtwo{fixed and coupled} replay, outage-aware dispatch\rtwo{, LOLD}};
					\path (ns.south west) -- (disp.south east) coordinate[midway] (mid);
					\node[box=violet, text width=9.91cm, minimum height=6.5mm, below=of mid] (idx) {\textbf{Indices:} LOLH, LOLE, EENS $\rightarrow$ $\log_{10}$ targets; 12 features};
					\node[wide=violet, below=of idx.south -| disp] (ml) {\textbf{Gradient-boosted surrogates} (Models A, B) $\cdot$ seven alternative models};
					\node[wide=gray, below=of ml] (ev) {\textbf{Evaluation}\\ band and compliance metrics $\cdot$ group Shapley and exact sensitivities $\cdot$ corrected tests $\cdot$ shifted and external systems};
					\foreach \n in {load,wind,conv} \draw[arr] (\n) -- (copt.north -| \n);
					\foreach \n in {ns,disp,smc}    \draw[arr] (copt.south -| \n) -- (\n);
					\foreach \n in {ns,disp}        \draw[arr] (\n) -- (idx.north -| \n);
					\draw[arr] (smc) -- (ml.north -| smc);
					\draw[arr] (idx) -- (ml.north -| idx);
					\draw[arr] (ml) -- (ev);
				\end{tikzpicture}
				\caption{Framework: scenario generation, paired adequacy evaluation with and without storage, chronological simulation, surrogate training and evaluation.}
				\label{fig:framework}
			\end{revblock}
			\vspace{-2mm}
		\end{figure}
		
		We keep scenarios by rejection sampling on the LOLH without storage. If a scenario has an LOLH between 0.01 and \red{30\,h/yr}, we always keep it. Any other scenario is kept with probability 0.1. This puts most of the data close to the standards, but still keeps some scenarios outside this range. In the training set, 59\% of the candidate scenarios were kept. The indices are fixed by the inputs, so the selection only changes which inputs we sample. It does not change the relationship between inputs and outputs that the surrogate learns.
		
		Table~\ref{tab:datasets} lists the datasets. The training set and an independent test set (different seed) follow the same distribution. Eight further test sets probe generalisation: a wind climate inside the training ranges but differently distributed, two wind climates outside them, two wind fleets beyond the training range, a structurally different conventional fleet, a different load shape and an external system. None of the test sets is used for training or tuning.
	\end{revblock}

	\begin{table}[htbp]
		\centering
		\begin{revblock}
			\caption{Datasets. Only the listed settings differ from the training set.\rthree{ RBTS: Roy Billinton Test System; RTS-GMLC: Reliability Test System of the Grid Modernization Laboratory Consortium.}}
			\label{tab:datasets}
			\resizebox{\textwidth}{!}{%
				\begin{tabular}{@{}llll@{}}
					\toprule
					\textbf{Dataset} & $N$ & \textbf{Seed} & \textbf{Difference from the training set} \\
					\midrule
					Training & 10000 & 42 & --- \\
					Independent test & 2000 & 20261 & none (new seed) \\
					In-support wind shift & 2000 & 20262 & mean speed \rthree{$\sim\mathcal{U}(5,7)$}\,m/s, $k\sim\mathcal{U}(1.5,2.0)$ (inside the training ranges) \\
					Low-wind climate & 2000 & 20266 & mean speed \rthree{$\sim\mathcal{U}(3.5,5)$}\,m/s (below the training range) \\
					High-shape climate & 2000 & 20267 & $k\sim\mathcal{U}(3,4)$ (above the training range) \\
					Wind extrapolation & 2000 & 20265 & $n_t\in[1500,2500]$ (3000--5000\,MW) \\
					Far wind extrapolation & 2000 & 20268 & $n_t\in[2500,5000]$ (5000--10000\,MW) \\
					Fleet shift & 2000 & 20263 & RBTS units~\cite{billinton1989rbts} scaled to 3405\,MW (11 units) \\
					Load-shape shift & 2000 & 20264 & RTS-GMLC 2020 load shape~\cite{barrows2020gmlc} (load factor 0.523) \\
					External system & 2000 & 20269 & RTS-GMLC fleet (93 units) and load, scaled to a 2850\,MW peak \\
					Chronological, training / test & 3000 / 1000 & 31 / 32 & \rtwo{independent draws;} adds sequential Monte Carlo simulation \\
					\bottomrule
			\end{tabular}}
		\end{revblock}
		\vspace{-2mm}
	\end{table}
	
	\subsection{Conventional Fleet and Load}
	\label{subsec:conv}
	
	The fleet comprises 32 units across \rev{nine} capacity classes
	(5$\times$12\,MW through 2$\times$400\,MW)\rev{ of the IEEE RTS-79~\cite{rts1979}, 3405\,MW in total}.
	Forced outage rates range from 0.01 to 0.12~\cite{billinton1996}.
	In each scenario, a random fraction
	$f_{\mathrm{ret}}\sim\mathcal{U}(0,\rev{0.20})$ of units are
	retired \rev{at random}, so the active fleet varies between \rev{80\%} and
	100\% of units.
	The expected available conventional capacity is
	$C_{\mathrm{conv}} = \sum_{i\in\mathcal{S}} c_i(1-r_i)$,
	where $\mathcal{S}$ is the surviving fleet, $c_i$ is
	\rev{unit} capacity, and $r_i$ is \rtwo{the forced outage rate (FOR)}.
	\rev{The IEEE RTS-79 hourly load model} with 2850\,MW
	peak is scaled per scenario by
	$\ell_s\sim\mathcal{U}(\rev{0.80,1.20})$, producing peak demands
	of \rev{2280--3420}\,MW.
	\rev{Without wind and storage\red{ and with the native 364-day (8736-h) load model}, the \rthree{scenario} generator reproduces the published RTS-79 indices exactly (9.39418\,h/yr, 1.36886\,day/yr, 1176\,MWh/yr)~\cite{allan1986rts}\red{; for scenario generation, the load model is extended to 8760\,h by repeating its last day}.}
	Three features characterise the conventional and load model:
	\textit{ConvAvailRatio}\,$=C_{\mathrm{conv}}/C_{\mathrm{rated}}$\rthree{, where $C_{\mathrm{rated}}=3405$\,MW is the rated capacity of the full fleet},
	\textit{ConvLoadRatio}\,$=C_{\mathrm{conv}}/\ell^{\mathrm{peak}}$,
	and \rev{\textit{LoadScale}\,$=\ell_s$, the multiplier on the reference load (not the ratio of mean to peak load)}. \rev{Table~\ref{tab:system} summarises the studied system.}
	
	\begin{table}[htbp]
		\centering
		\begin{revblock}
			\caption{Studied system and sampled parameters.\rthree{ SoC: state of charge; EFORd: equivalent forced outage rate on demand; AR(1): first-order autoregressive process.}}
			\label{tab:system}
			\resizebox{\textwidth}{!}{%
				\begin{tabular}{@{}lll@{}}
					\toprule
					\textbf{Component} & \textbf{Model} & \textbf{Parameters} \\
					\midrule
					Conventional fleet & IEEE RTS-79, two-state units & 32 units, 3405\,MW, FOR 0.01--0.12; retired fraction $\mathcal{U}(0,0.20)$, random units \\
					Load & IEEE RTS-79 hourly model  & peak 2850\,MW $\times\,\ell_s$, $\ell_s\sim\mathcal{U}(0.80,1.20)$ \\
					Wind resource & Weibull, single area & mean speed $\mathcal{U}(5,10)$\,m/s, shape $\mathcal{U}(1.5,3.0)$; drought with probability 0.06 \\
					Wind turbines & 2\,MW, 3/12/25\,m/s & 100--1500 turbines; FOR 0.04; multi-turbine curve \\
					BESS & single unit & $P_s\sim\mathcal{U}(50,600)$\,MW, $\delta\sim\mathcal{U}(1,6)$\,h, $\eta\sim\mathcal{U}(0.70,0.98)$, FOR 0.05 \rtwo{(EFORd)} \\
					Load-based dispatch & greedy, risk-aware, daily foresight & SoC$_0=0.5E_s$, SoC$_{\min}=0.1E_s$, $\varepsilon=3/8760$\rtwo{, $\Delta t=1$\,h} \\
					Chronological simulation & sequential Monte Carlo & Markov units\rtwo{ \& battery}, AR(1) wind, outage-aware dispatch; up to 5000 years \\
					Network & single area & no transmission constraints \\
					\bottomrule
			\end{tabular}}
		\end{revblock}
		\vspace{-2mm}
	\end{table}
	
	\subsection{Wind Resource and Parametric Consistency}
	\label{subsec:wind}

	\rev{The mean wind speed $\bar{v}\sim\mathcal{U}(5,10)$\,m/s and the Weibull shape $k_w\sim\mathcal{U}(1.5,3.0)$~\cite{justus1978} are sampled \rthree{for} each scenario; the scale parameter is $\lambda_w=\bar{v}/\Gamma(1+1/k_w)$ and the standard deviation follows exactly, so no clipping is needed.}

	A wind drought is applied \rev{with probability 0.06} by
	scaling $\lambda_w$ by $f_d\sim\mathcal{U}(0.40,0.70)$.
	{The stored \textit{WindMu} and \textit{WindSD} features
		are recomputed from the updated $\lambda_w'$ as
		\rev{$\bar{v}'$}$ = \lambda_w'\,\Gamma(1+1/k_w)$ and
		\rev{$\sigma_v'$}$ = \lambda_w'\sqrt{\Gamma(1+2/k_w)-\Gamma(1+1/k_w)^2}$}
	so that both the COPT and the stored features describe the
	same drought-modified resource.
	\rev{Scaling} $\lambda_w$ without
	updating the stored features \rev{causes} a systematic
	feature--label mismatch in drought scenarios\rev{ (Section~\ref{subsec:consistency})}.

	The wind farm capacity factor is derived from the Weibull distribution using a \red{generic piecewise} power
	curve ($v_{\mathrm{ci}}=3$\,m/s, $v_r=12$\,m/s,
	$v_{\mathrm{co}}=25$\,m/s)\rev{, averaged over a Gaussian spread of speeds across the fleet ($\sigma=0.1v$, multi-turbine curve $p_f$~\cite{norgaard2004}) and over turbine outages (FOR $q_t=0.04$)}:
	\begin{equation}
		\rev{\mathrm{CF} = (1-q_t)\int_0^\infty p_f(v)\,f_W(v;k_w,\lambda_w)\,\mathrm{d}v,}
		\label{eq:cf}
	\end{equation}
	\rev{where $f_W$ is the Weibull density.}
	Fleet size is $n_t\sim\mathcal{U}_{\mathbb{Z}}(100,1500)$
	turbines \rthree{(discrete uniform)} at 2\,MW each, giving rated wind capacity
	$W_{\mathrm{rated}}\in[200,3000]$\,MW.
	Because CF is derived from the same $(\lambda_w,k_w)$
	pair used to build the wind COPT, it is consistent with
	the COPT state probabilities by construction\rtwo{, and so is the feature \textit{WindLoadRatio} defined below; a capacity factor sampled independently of the Weibull parameters would not be}.
	The wind output distribution is reduced to \rev{41} discrete
	capacity states spanning $[0,W_{\mathrm{rated}}]$ by \rev{mean-preserving apportioning of 0.05\,m/s speed bands combined with the binomial number of available turbines}, yielding the wind COPT
	$\{(p_j,\pi_j)\}_{j=1}^{\rev{41}}$\rev{; LOLH is within 0.4\% (median) of a 101-state reduction}.

	The derived feature \textit{WindLoadRatio}\,$=\mathrm{CF}
	\times W_{\mathrm{rated}}/\ell^{\mathrm{peak}}$ is the
	\rev{strongest wind-related} driver (Section~\ref{subsec:shap_results}).
	It represents mean wind output as a fraction of peak
	demand: a high value means wind covers a large portion of
	peak demand, reducing the residual load that the
	conventional fleet must supply and directly lowering
	the probability of a capacity shortfall.

	\subsection{COPT Combination and Reliability Calculation}

	Conventional and wind COPTs are convolved: combined
	available capacity is $C_{ij}=C_i^{\mathrm{conv}}+
	p_j^{\mathrm{wind}}$ with joint probability
	$\pi_i^{\mathrm{conv}}\cdot\pi_j^{\mathrm{wind}}$;
	states with identical $C_{ij}$ are merged.
	\rev{LOLH, LOLE} and EENS are computed from the combined COPT and
	net load $\ell_t^{\mathrm{net}}$ (defined below) as:
	\begin{equation}
		\rev{\mathrm{LOLH}} = \sum_{t=1}^{8760}
		\sum_{j:C_j<\ell_t^{\mathrm{net}}} \pi_j, \quad
		\rev{\mathrm{LOLE} = \sum_{d=1}^{365}\sum_{j:C_j<\hat{\ell}_d^{\mathrm{net}}} \pi_j,} \quad
		\mathrm{EENS} = \sum_{t=1}^{8760} \sum_j
		\max(0,\ell_t^{\mathrm{net}}-C_j)\,\pi_j\rev{,}
		\label{eq:reliability}
	\end{equation}
	\rev{where \rthree{$(C_j,\pi_j)$ are the merged states of the combined COPT, }$\hat{\ell}_d^{\mathrm{net}}$ is the daily peak\red{ of the net load, so that each daily term is the loss-of-load probability of the riskiest hour of the day}. In this system LOLE $\approx0.145\,$LOLH\red{ (median over the training scenarios), and scenarios with \rthree{an} LOLE of 0.1\,day/yr have a median LOLH of about 0.63\,h/yr; the ratio is system-specific~\cite{stephen2022lole}. This \rtwo{daily-peak LOLE, the quantity defined in BAL-502-RF-03~\cite{nerc_bal502} and used for all 0.1\,day/yr compliance decisions in this paper,} is a lower bound on the expected number of days with a shortfall\rtwo{ (LOLD)}: in the chronological simulation without storage, \rtwo{LOLD} exceeds it by a median of 36\%}. Because the method is non-chronological, these expected indices are exact for any storage schedule fixed in advance from the load and the COPT, whatever the chronology of outages (by linearity of expectation); dispatch that reacts to the realised system state requires simulation (Section~\ref{subsec:smc}).}
	\red{All three} targets are log-transformed:
	\rev{$\mathrm{LOLH}_{\log}=\log_{10}(\mathrm{LOLH}+10^{-6})$}
	and similarly for \rev{LOLE and} EENS, compressing the
	multi-order-of-magnitude range into a smooth regression
	target.

	\subsection{BESS Dispatch Model}
	\label{subsec:bess}

	BESS is modelled as a load-modifying layer rather than
	a third COPT, preserving the reliability formulas\rtwo{~\eqref{eq:reliability}}:
	\rev{$\ell_t^{\mathrm{net}}=\max(0,\ell_t-d_t)$}, where $d_t$ is the dispatch power
	(positive = discharge\rev{; charging is added to the load}).
	\rtwo{Three} parameters are sampled per scenario:
	rated power $P_s\sim\mathcal{U}(50,600)$\,MW
	(\emph{independent of peak load} to avoid spurious
	correlation); duration
	$\delta\sim\mathcal{U}(1,6)$\,h;
	and \rev{round-trip} efficiency $\eta\sim\mathcal{U}(0.70,0.98)$\rev{, applied on charging}. \rtwo{The} \rev{nameplate} energy capacity \rtwo{is derived as} $E_s=P_s\delta$\,MWh\rtwo{, and the time step is $\Delta t=1$\,h, so that a power of 1\,MW held for one step moves 1\,MWh}.
	The greedy dispatch targets the top
	$\delta_d\sim\mathcal{U}(0.01,0.10)$ fraction of annual
	load hours for discharge --- concentrating storage on the
	extreme peaks that drive \rev{LOLH} --- and charges during the
	bottom $\delta_c\sim\mathcal{U}(0.10,0.30)$ fraction.
	A single sequential pass over 8760 hours preserves
	energy causality (\rtwo{the state of charge,} SoC\rtwo{,} at hour $t$ depends only on prior
	hours).
	During a discharge hour,
	$d_t=\min(P_s,\,\mathrm{SoC}_{t-1}-\mathrm{SoC}_{\min})$
	and $\mathrm{SoC}_t=\mathrm{SoC}_{t-1}-d_t$.
	During a charge hour, the grid draws
	$c_t=\min(P_s,\,(E_s-\mathrm{SoC}_{t-1})/\eta)$\,MW
	and $\mathrm{SoC}_t=\mathrm{SoC}_{t-1}+c_t\eta$.
	SoC is initialised at $0.5\,E_s$ and bounded below by
	$\mathrm{SoC}_{\min}=0.10\,E_s$ to prevent deep discharge\rtwo{, so the usable energy is $0.9E_s$, of which $0.4E_s$ is available at the start; $\delta$ is therefore the nameplate duration, not the duration available for discharge. The fractions $\delta_d$ and $\delta_c$ are sampled but are not features of the surrogate, so they act as unobserved inputs of the greedy targets (Section~\ref{subsec:bess_results})}. \red{This load-ranked rule differs from the `greedy' policy of~\cite{evans2019}, which discharges into realised shortfalls and corresponds to the outage-aware rule below.}%
	\begin{revblock}
		The battery \rthree{has} a forced outage rate of 0.05, \red{the equivalent forced outage rate \rtwo{on demand (EFORd)} that ISO New England proposes for batteries}~\cite{isone2025}. \rtwo{In the COPT evaluation the availability of the battery is not sampled.} For a schedule fixed in advance and an outage independent of the system state, each index is then $0.95X_{\mathrm{storage}}+0.05X_{\mathrm{no\,storage}}$\rtwo{. This mixture is exact if the battery is available or unavailable for a whole year; otherwise it neglects the effect of an outage on the later state of charge, for example a missed charge that leaves less energy for a later discharge. The chronological simulation quantifies this effect (Sections~\ref{subsec:smc} and~\ref{subsec:physical})}. The greedy rule uses only the load ranking and ignores the state of the generation fleet. Two further load-based rules use the COPT.

		\emph{Risk-aware.} Let $Q_\varepsilon$ be the largest load level for which the combined COPT gives a loss-of-load probability of at most $\varepsilon$; it reflects wind, conventional outages and retirements together. The threshold is tied to the hourly standard: $\varepsilon=3/8760=3.4\times10^{-4}$, the average hourly loss-of-load probability of a system at 3\,h/yr. In a single chronological pass, the battery discharges in any hour with $\ell_t>Q_\varepsilon$, but only by $\min(P_s,\,\mathrm{SoC}_{t-1}-\mathrm{SoC}_{\min},\,\ell_t-Q_\varepsilon)$, which conserves energy for later risky hours; it charges in hours with $\ell_t<Q_\varepsilon$, never raising the net load above $Q_\varepsilon$. Charging still raises the loss-of-load probability of the charging hours towards $\varepsilon$; this increment is computed for every scenario (Section~\ref{subsec:physical}).

		\emph{Daily load-foresight water-filling.} For each day, the battery receives the energy it can recharge that day without exceeding $Q_\varepsilon$ (at most $E_s-\mathrm{SoC}_{\min}$) and discharges it by water-filling: the day's highest loads are reduced to a common level subject to $P_s$. Because the expected unserved energy of an hour is a convex function of its net load, this allocation minimises the day's EENS \red{for the given discharge energy} among schedules that know the day's load but not the outages\red{; it ignores the effect of charging on EENS and the transfer of energy between days}. The required charge is drawn from the day's lowest-load hours\rtwo{, so each day is planned as a closed cycle whose discharge equals its recharge, without tracking the SoC carried over from the previous day; the coupled replay of Section~\ref{subsec:smc} checks whether this plan is feasible}. LOLH, being a step function of the net load, is not minimised by this schedule.

		\emph{Outage-aware (chronological simulation only).} In every hour with a realised shortfall the battery discharges $\min(P_s,\,\mathrm{SoC}_{t-1}-\mathrm{SoC}_{\min},\,\text{shortfall})$, and in every hour with a surplus it charges $\min(P_s,\,(E_s-\mathrm{SoC}_{t-1})/\eta,\,\text{surplus})$. \red{Within a shortfall event, this \rthree{discharge rule} coincides for a single store with the EENS-minimising policy of~\cite{evans2019}, which requires no knowledge of the future; across events it is a heuristic~\cite{zachary2021}.}
	\end{revblock}

	This formulation captures the adequacy contribution of storage through peak shaving but not its broader economic value in energy arbitrage, frequency regulation, or reserve markets.
	The marginal-contribution analysis in Section~\ref{subsec:bess_results} therefore quantifies
	only the adequacy dimension\rev{, for a single battery in a single-area system}.

	\begin{revblock}
		\subsection{Chronological Simulation}
		\label{subsec:smc}

		For the two chronological datasets each scenario is also simulated by sequential Monte Carlo\rthree{ (SMC)}\rtwo{ with an hourly time step}. Conventional units follow two-state Markov chains with geometric up and down times whose means are the RTS-79 \rtwo{mean time to failure (MTTF) and mean time to repair (MTTR)}, so their unavailability equals the FOR. The reference wind speed is a Gaussian \rtwo{first-order autoregressive,} AR(1)\rtwo{,} process (lag-1 correlation 0.97) transformed to the scenario's Weibull distribution and passed through the same fleet power curve, with turbine availability drawn each hour; as in the COPT, wind is independent of the load hour. The battery follows a two-state availability process\rtwo{, sampled hour by hour,} with FOR 0.05 and a mean repair time of 24\,h. The AR(1) correlation and the repair time are assumptions; they do not affect the expected indices of \rtwo{fixed} load-based schedules and act only through the outage-aware dispatch\rtwo{ and the coupled replay described below}. All policies see the same simulated outage and wind histories. Years are simulated in batches of 250 until the coefficient of variation of \red{the estimated} EENS \red{(standard error divided by the mean)} falls below 5\% for both the no-storage and the outage-aware policy, with a minimum of 500 and a maximum of 5000 years; the median coefficient of variation of EENS was 4.2\% without storage and 6.0\% with outage-aware dispatch\red{. In 59\% of the scenarios the 5000-year limit was reached before the criterion was met, so the outage-aware targets carry some Monte Carlo noise}.

		\begin{rtwoblock}
		Each simulation also replays the three load-based schedules, in two ways. In the \emph{fixed replay}, the schedule is applied unchanged while the battery is available and the load is served without storage while it is not, so an outage does not change the later schedule or SoC; this reproduces the 0.95/0.05 mixture and checks the COPT evaluation. In the \emph{coupled replay}, the planned charging and discharging powers are executed only while the battery is available and within its SoC limits: a charge missed during an outage is not recovered, a discharge missed during an outage leaves the energy stored, and the resulting SoC is carried forward. Both replays use the same SoC equations as the COPT evaluation. The coupled replay therefore measures the effect of the two simplifications of the load-based rules, the 0.95/0.05 mixture and the closed daily cycle of daily foresight. The simulation also counts the days with at least one hour of shortfall (LOLD). The daily-peak LOLE is not defined for outage-aware dispatch, whose net load depends on the realised outages, so LOLD is reported instead and no LOLE surrogate is trained for this rule. The coupled replay and the LOLD of the load-based rules were computed for the 1000 chronological test scenarios.
		\end{rtwoblock}
	\end{revblock}

	\subsection{Feature Set and Target Distributions}

\begin{figure}[htbp]
		\centering
		\includegraphics[width=0.85\textwidth]{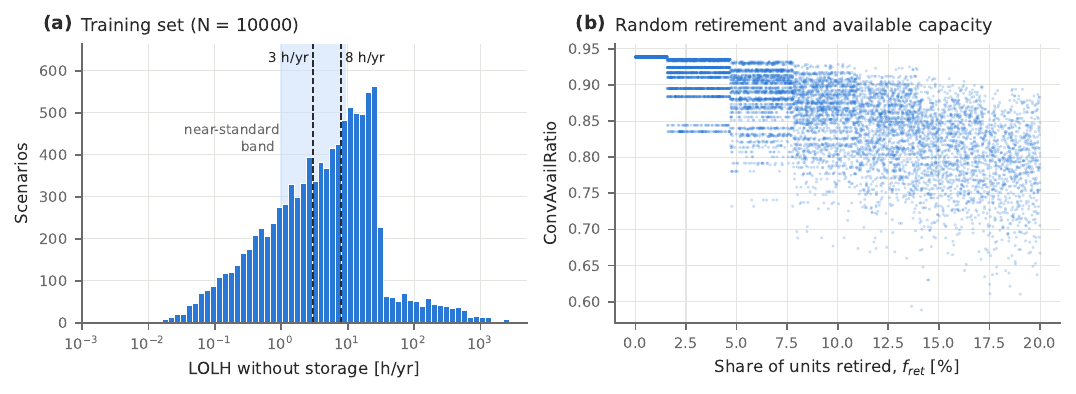}
		\caption{\rev{(a) LOLH without storage in the training set; shaded: near-standard band; dashed: 3 and 8\,h/yr. (b) Share of retired units and available conventional capacity.}}
		\label{fig:targets}
	\end{figure}

	Table~\ref{tab:features} defines all twelve features and \rev{the targets}.
	Features 1--8 \rev{describe the system without storage}; features 9--12 are BESS-specific.
	\rev{Figure~\ref{fig:targets}a shows the distribution of LOLH without storage: median 5.1\,h/yr, 92\% of scenarios in 0.01--30\,h/yr and 40\% in the near-standard band 0.95--9.5\,h/yr (3\,h/yr $\pm$ half a decade). Without storage, 41\%, 59\% and 18\% of training scenarios meet the 3\,h/yr, 8\,h/yr and 0.1\,day/yr standards. Retirement is random, so the available capacity varies widely for a given number of retired units (Fig.~\ref{fig:targets}b).}

	\begin{table}[htbp]
		\centering
		\caption{Feature and target definitions. \rev{Ranges and means of the training set.}}
		\label{tab:features}
		\resizebox{\textwidth}{!}{%
			\begin{tabular}{@{}clllll@{}}
				\toprule
				\textbf{\#} & \textbf{Name} & \textbf{Definition}
				& \textbf{Range} & \textbf{Mean}
				& \textbf{Physical meaning} \\
				\midrule
				\multicolumn{6}{l}{\textit{Shared features}} \\[2pt]
				1 & \rev{\textit{LoadScale}} & \rev{$\ell_s$}
				& \rev{[0.80,\,1.20]} & \rev{0.94}
				& Demand scaling relative to reference \\[2pt]
				2 & \textit{ConvAvailRatio} & $C_{\mathrm{conv}}/C_{\mathrm{rated}}$
				& \rev{[0.59,\,0.94]} & \rev{0.87}
				& Fraction of rated conventional capacity available \\[2pt]
				3 & \textit{ConvLoadRatio} & $C_{\mathrm{conv}}/\ell^{\mathrm{peak}}$
				& \rev{[0.64,\,1.40]} & \rev{1.12}
				& Conventional adequacy relative to peak demand \\[2pt]
				4 & \textit{WindRatedMW} & $n_t \times 2$\,MW
				& [200,\,3000]\,MW & \rev{1658}
				& Total rated wind capacity \\[2pt]
				5 & \textit{CapacityFactor} & CF from~\eqref{eq:cf}
				& \rev{[0.00,\,0.54]} & \rev{0.31}
				& Wind energy yield per rated capacity unit \\[2pt]
				6 & \textit{WindLoadRatio} & $\mathrm{CF}{\times}W_{\mathrm{rated}}/\ell^{\mathrm{peak}}$
				& \rev{[0.00,\,0.66]} & \rev{0.19}
				& Mean wind output as fraction of peak demand \\[2pt]
				7 & \textit{WindMu} & \rev{$\bar{v}'$} (drought-adjusted)
				& \rev{[2.0,\,10.0]}\,m/s & \rev{7.45}
				& Mean Weibull wind speed \\[2pt]
				8 & \textit{WindSD} & \rev{$\sigma_v'$} (drought-adjusted)
				& \rev{[0.9,\,6.6]}\,m/s & \rev{3.60}
				& Wind speed standard deviation \\[2pt]
				\midrule
				\multicolumn{6}{l}{\textit{BESS-specific features}} \\[2pt]
				9  & \textit{StorageRatedMW} & $P_s{\sim}\mathcal{U}(50,600)$\,MW
				& [50,\,600]\,MW & \rev{324} & Rated discharge power \\[2pt]
				10 & \textit{StorageEnergyMWh} & $E_s{=}P_s\delta$
				& [50,\,3600]\,MWh & \rev{1142} & \rev{Nameplate} energy capacity \\[2pt]
				11 & \textit{StorageEfficiency} & $\eta{\sim}\mathcal{U}(0.70,0.98)$
				& [0.70,\,0.98] & 0.84 & Round-trip efficiency \\[2pt]
				12 & \rev{\textit{StorageDuration}} & $\delta{=}E_s/P_s$\,h
				& [1,\,6]\,h & 3.5 & \rtwo{Nameplate} storage duration \\[2pt]
				\midrule
				\multicolumn{6}{l}{\textit{Targets} \rev{(per index and dispatch rule; greedy shown)}} \\[2pt]
				13 & \rev{$\mathrm{LOLH}_{\log}$} & \rev{$\log_{10}(\mathrm{LOLH}{+}10^{-6})$}
				& \rev{[$-$1.98,\,3.43]} & \rev{0.59} & \rev{Log LOLH [h/yr]} \\[2pt]
				14 & \rev{$\mathrm{LOLE}_{\log}$} & \rev{$\log_{10}(\mathrm{LOLE}{+}10^{-6})$}
				& \rev{[$-$2.72,\,2.36]} & \rev{$-$0.24} & \rev{Log \rtwo{daily-peak} LOLE [day/yr]} \\[2pt]
				15 & $\mathrm{EENS}_{\log}$ & $\log_{10}(\mathrm{EENS}{+}10^{-6})$
				& \rev{[$-$0.08,\,5.92]} & \rev{2.67} & Log EENS [MWh/yr] \\
				\bottomrule
			\end{tabular}%
		}
	\end{table}

	\section{\rtwo{Surrogate Model Methodology}}
	\label{sec:method}

	\subsection{Model Architecture and Training Protocol}
	\label{subsec:model}

	XGBoost builds an ensemble of $T$ regression trees sequentially, with tree $f_t$ fitted to minimise the regularised objective
	\begin{equation}
		\mathcal{L}^{(t)} =
		\sum_i \rtwo{\varphi}(y_i,\hat{y}_i^{(t-1)}+f_t(\mathbf{x}_i))
		+ \gamma J + \tfrac{1}{2}\lambda\!\sum_j w_j^2
		+ \alpha\!\sum_j|w_j|,
		\label{eq:xgb}
	\end{equation}
	where \rtwo{$\varphi$ is the squared-error loss,} $J$ is leaf count, $w_j$ are leaf weights, and $\gamma,\lambda,\alpha$ are regularisation coefficients~\cite{chen2016xgb}.
	XGBoost is preferred over random forests, which average independently grown trees and therefore lack the residual-correction mechanism of boosting, and over deep neural networks, which typically
	require larger datasets and more extensive tuning to match gradient-boosted trees on structured tabular data of this scale~\red{\cite{grinsztajn2022,shwartzziv2022}}. \rev{Section~\ref{subsec:perf} tests this against seven alternatives, including the gradient-boosting implementations LightGBM~\cite{ke2017lightgbm} and CatBoost~\cite{prokhorenkova2018catboost}}. \rtwo{\rthree{CatBoost turns out to be more accurate than XGBoost (Section~\ref{subsec:perf}) and, like every tree ensemble, admits exact Shapley values~\cite{lundberg2020}.} XGBoost is nevertheless retained for the main analyses because it is cheaper to train and to explain.} 

	\rev{A separate model is trained for each index, dispatch rule and the no-storage case.} \textbf{Model~A} (12 features) is the primary prediction
	model. \textbf{Model~B} (8 shared features only) \rev{quantifies the marginal contribution of the BESS features}. \rev{The models are trained on the 10000 training scenarios (outage-aware: 3000 chronological scenarios) and evaluated on the test sets of Table~\ref{tab:datasets}.} Hyperparameters are selected via \red{\texttt{RandomizedSearchCV}} with 30 iterations\rthree{,} 5-fold \rtwo{cross-validation (CV)}\rthree{ and root mean square error (RMSE)} \rtwo{scoring}, conducted independently per target \rev{and feature set}.

	\subsection{Hyperparameter Search Space}

	Table~\ref{tab:hparam} lists the search space and best parameters.
	\begin{table}[htbp]
		\centering
		\caption{XGBoost hyperparameter search space and best values\rev{ (Model~A)}}
		\label{tab:hparam}
		\resizebox{\textwidth}{!}{%
		\begin{tabular}{@{}lllll@{}}
			\toprule
			\textbf{Parameter} & \textbf{Search range}
			& \rev{\textbf{No storage, greedy}} & \rev{\textbf{Risk, foresight}} & \rev{\textbf{Outage-aware}} \\
			\midrule
			\texttt{n\_estimators} & \{300,500,700,900\rev{,1200}\} & \rev{1200} & \rev{900} & \rev{700} \\
			\texttt{max\_depth} & \{\rev{3},4,5,6,7,8\} & \rev{4} & \rev{3} & \rev{3} \\
			\texttt{learning\_rate} & \rev{\{0.01,0.03,0.05,0.10\}} & \rev{0.03} & \rev{0.10} & \rev{0.03} \\
			\texttt{subsample} & \{0.60,\ldots,1.00\} & \rev{0.60} & \rev{0.80} & \rev{0.60} \\
			\texttt{colsample\_bytree} & \{0.50,\ldots,1.00\} & 1.00 & \rev{1.00} & \rev{0.70} \\
			\texttt{min\_child\_weight} & \{1,3,5,7\} & \rev{1} & \rev{3} & \rev{1} \\
			\texttt{reg\_alpha}~($\alpha$) & \{0.0,0.01,0.1\} & \rev{0.0} & \rev{0.1} & \rev{0.0} \\
			\texttt{reg\_lambda}~($\lambda$) & \{0.5,1.0,2.0\rev{,5.0}\} & \rev{5.0} & \rev{5.0} & \rev{1.0} \\
			\bottomrule
		\end{tabular}}
	\end{table}
	\rev{Typically 1--8 of the 30 configurations were within one standard error of the best CV score, so the differences between the selected configurations are not interpreted.} \rtwo{\rthree{Several selected values lie on a boundary of the grid; an extended search (up to 2500 trees and an L2 penalty of 20) changed the cross-validation RMSE by less than one standard error.}}

	\begin{revblock}
		\subsection{Evaluation Metrics}

		Accuracy is reported on the log targets with \rtwo{the coefficient of determination} $R^2$, \rtwo{the \rthree{RMSE} and the mean absolute error (MAE)}, and in physical terms by the median and 95th percentile of the multiplicative error $10^{|\hat{y}-y|}$ and the share of predictions within a factor of two of the exact index. Because $R^2$ over all scenarios is dominated by the spread between scenarios, \rthree{the RMSE is} also reported for the near-standard band (LOLH without storage 0.95--9.5\,h/yr)\rthree{, and the bias} for five adequacy bands. Bootstrap 95\% confidence intervals (1000 resamples) are given for $R^2$ and RMSE.

		Compliance is classified under three standards: LOLH $\le3$\,h/yr, LOLH $\le8$\,h/yr (from the LOLH surrogates) and \rtwo{daily-peak} LOLE $\le0.1$\,day/yr (from the LOLE surrogates). The positive class is ``compliant''. \rthree{The balanced accuracy} is reported together with the accuracy of always predicting the majority class, $F_1$, the area under the precision--recall curve (PR-AUC) and the false-pass rate, that is the share of non-compliant systems predicted to comply. A conservative variant declares compliance only if the predicted index is below the threshold divided by 1.5.

		\subsection{Alternative Models and Statistical Testing}

		Seven alternative models are trained on the same 10000 scenarios and evaluated on the same test set: linear regression, ridge regression with all quadratic terms, random forest, a multilayer perceptron\rthree{ (MLP)}, Gaussian process\rthree{ (GP)} regression with an automatic-relevance-determination\rthree{ (ARD) radial basis function (RBF)} kernel, LightGBM and CatBoost. \red{Such models have captured complicated nonlinear patterns in many fields, for example neural networks in energy price-index forecasting~\cite{nn2025energyindex}.} Every model with tunable hyperparameters, including XGBoost, receives the same budget of 20 random configurations with 3-fold cross-validation\red{; XGBoost is therefore retuned for this comparison, and its errors agree with those of Model~A to three decimals}. For the Gaussian process, whose likelihood gradient for 10000 points does not fit in memory, the kernel hyperparameters are fitted on 3000 scenarios and the posterior is conditioned on all 10000. Differences in RMSE are given with paired bootstrap 95\% intervals.

		The contribution of the storage features is measured by the RMSE reduction of Model~A relative to Model~B, each with its own tuned hyperparameters. The training and test sets are pooled and split at random 15 times with the original test-set size, and both models are retrained on every split. Because the splits overlap, the naive paired $t$-test is too liberal, and the corrected resampled $t$-test of Nadeau and Bengio~\cite{nadeau2003} is used, with Holm adjustment~\cite{holm1979} over the ten targets. The no-storage targets act as a control.

		\subsection{Attribution and Exact Sensitivities}
		\label{subsec:attr}

		Shapley values describe how the trained surrogate uses its inputs, and with dependent features their allocation depends on the reference distribution~\cite{janzing2020,aas2021}. TreeSHAP values are therefore computed in the path-dependent and interventional forms~\cite{lundberg2020}, the latter with 200 training scenarios as background, together with exact interventional Shapley values of three feature groups: conventional supply and load (\rthree{\textit{LoadScale}, \textit{ConvAvailRatio}, \textit{ConvLoadRatio}}), wind (the five wind features) and storage (the four storage features)~\cite{jullum2021group}. With three groups all eight coalitions are evaluated exactly, which avoids splitting credit arbitrarily among deterministically related features. \rtwo{Because \textit{WindLoadRatio} contains the peak load, a coalition that took the wind features from one scenario and \textit{LoadScale} from another would describe an impossible system. The coalitions are therefore built from primitive inputs: \rtwo{load scale and expected conventional capacity} (conventional group); capacity factor, rated wind capacity, \textit{WindMu} and \textit{WindSD} (wind group); and the four storage parameters. The inputs of the coalition's groups are taken from the explained scenario and the others from the background scenario, and \textit{ConvAvailRatio}, \textit{ConvLoadRatio} and \textit{WindLoadRatio} are recomputed from them, so that every evaluated feature vector describes a possible system.} Confidence intervals come from \rtwo{200} retrainings on bootstrap resamples of the training set, so they include the variability of the model\rtwo{; a second bootstrap over the 300 explained and the 200 background scenarios, with the model fixed, gives the sampling uncertainty of the attribution itself}. As a check that does not use Shapley values, the \rthree{scenario} generator computes exact finite-difference sensitivities on 500 test scenarios: one primitive input is moved up and down, all features are recomputed consistently, and the indices are re-evaluated\rthree{ (storage power is moved with the duration fixed, so the energy capacity changes with it, and the duration with the power fixed)}; the surrogate is given the same perturbed feature vectors.
	\end{revblock}

	\section{Results}
	\label{sec:results}

	\begin{revblock}
		\subsection{Validation and Adequacy Effect of Storage}
		\label{subsec:physical}

		Figure~\ref{fig:smc}a compares the COPT values with the chronological simulation for the 4000 chronological scenarios. Without storage the median ratio of simulated to COPT LOLH is $10^{-0.003}$ (interquartile range $10^{-0.012}$ to $10^{0.007}$) and $R^2=0.999$; 94\% of the scenarios agree in EENS within two standard errors of the simulation. When the three load-based schedules are replayed in the simulation\rtwo{ (fixed replay)}, the agreement is the same, so the COPT evaluation of these rules is exact up to Monte Carlo error. \rtwo{When the replay is coupled to the battery (Section~\ref{subsec:smc}), LOLH rises on average by 0.2\% (greedy), 0.4\% (risk-aware) and 1.8\% (daily foresight), and in 95\% of the 1000 chronological test scenarios by less than a factor of 1.004, 1.010 and 1.051; the batteries deliver 91\%, 94\% and 93\% of the planned discharge energy. Near the standard, the median LOLH \rthree{changes} of $-$4.5\%, $-$20.6\% and $-$44.3\% in the fixed replay become $-$4.3\%, $-$20.3\% and $-$43.5\% in the coupled replay. Neither the 0.95/0.05 mixture nor the closed daily cycle of daily foresight therefore changes the storage effect by more than one percentage point.} The outage-aware rule (Fig.~\ref{fig:smc}b) lowers LOLH much further than daily foresight in almost every scenario.

		\begin{figure}[htbp]
			\centering
			\includegraphics[width=0.85\textwidth]{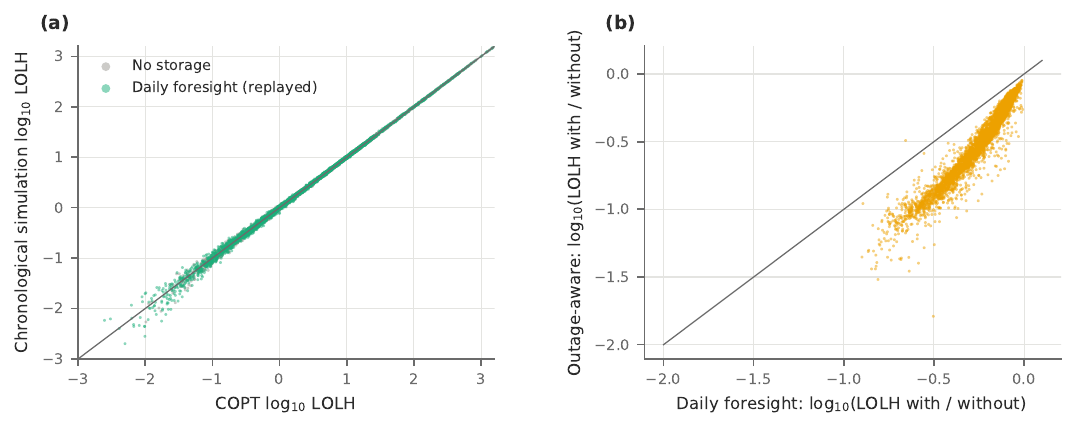}
			\caption{Chronological simulation of 4000 scenarios. (a) LOLH from the COPT and from the simulation, without storage and for the replayed daily-foresight schedule. (b) $\log_{10}$ ratio of LOLH with and without storage under daily-foresight (COPT) and outage-aware (simulation) dispatch.}
			\label{fig:smc}
		\end{figure}

		Figure~\ref{fig:effect} and Table~\ref{tab:effect} show the effect of storage. Near the standard, storage reduces LOLH by a median of 4\% under greedy, 21\% under risk-aware, 44\% under daily-foresight and 71\% under outage-aware dispatch; the EENS reductions are 4\%, 22\%, 48\% and 57\%. The same battery therefore changes LOLH by a few per cent or by more than two-thirds depending on how it is dispatched\rtwo{: a COPT study that assumes greedy, risk-aware or daily-foresight dispatch credits the battery with about 6\%, 30\% or 62\% of the LOLH reduction it achieves when it is dispatched against realised shortfalls}. Greedy dispatch spends energy in high-load hours whatever the state of the fleet\rtwo{, charges in low-load hours whatever the available capacity, and can be empty when later, riskier hours arrive}; the load-based risk rules spend it in hours of high expected risk, many of which turn out to have no shortfall; the outage-aware rule spends energy only when a shortfall occurs and can cover short and shallow shortfalls completely. \rtwo{The LOLH remaining with storage thus differs by a factor of about 3.3 between greedy and outage-aware dispatch, similar to the factor of about three (2--6\,h/yr) that Gonzato \textit{et al.}~\cite{gonzato2023} found among outage-aware strategies at equal EENS; here the EENS differs as well (4\% against 57\%), because the load-based rules do not see the outages. Under daily foresight and outage-aware dispatch, the relative reduction falls steadily as the system becomes less adequate, in line with the variation of storage capacity credit with system adequacy~\cite{dratsas2025}; the risk-aware rule is most effective near the standard, to which its threshold is tied.} The effect falls in the most capacity-short systems\rtwo{, where even the largest sampled battery (600\,MW$\times$6\,h $=3600$\,MWh) cannot close shortfalls caused by coincident forced outages, low wind output and high demand~\cite{esig2024}}: above 30\,h/yr the outage-aware reduction is 55\% for LOLH and 40\% for EENS.

		\rtwo{Daily-peak} LOLE responds differently: greedy and risk-aware dispatch reduce it by only 1\% and 8\% near the standard, whereas daily foresight reduces it by 68\%, because flattening the daily peak is exactly what the \rtwo{daily-peak} index measures. \rtwo{The simulated number of days with a shortfall (LOLD) shows how much of this is real. On the 1000 chronological test scenarios near the standard (load-based rules in the coupled replay), LOLD falls by 2\%, 12\%, 55\% and 74\% under greedy, risk-aware, daily-foresight and outage-aware dispatch, against daily-peak LOLE reductions of 1\%, 7\% and 68\% for the load-based rules on the same scenarios. Daily foresight thus removes fewer shortfall days than its daily-peak LOLE suggests: flattening the daily profile leaves several hours with similar risk, and the probability of a shortfall in at least one of them exceeds the largest hourly probability that the daily-peak index counts. The ranking of the rules is the same for every index.}

		\begin{figure}[htbp]
			\centering
			\includegraphics[width=0.85\textwidth]{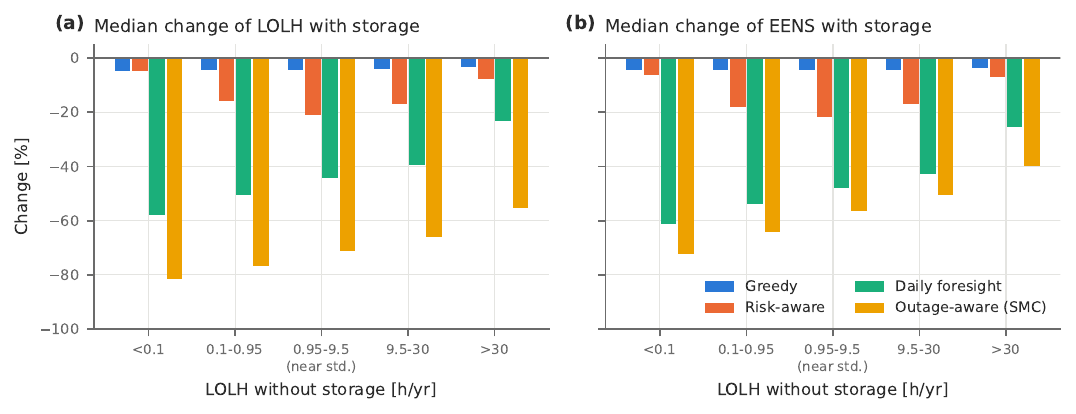}
			\caption{Median change of (a) LOLH and (b) EENS caused by storage, by LOLH without storage and dispatch rule (4000 chronological scenarios; load-based rules from the COPT, outage-aware rule from the simulation).}
			\label{fig:effect}
		\end{figure}

		\begin{table}[htbp]
			\centering
			\caption{Median change of the indices caused by storage [\%], by LOLH without storage. LOLH and EENS: 4000 chronological scenarios\rtwo{ ($n$ per band)}; \rtwo{daily-peak} LOLE: 10000 training scenarios\rtwo{ (374, 1886, 4044, 2913 and 783 per band)}.}
			\label{tab:effect}
			\resizebox{\textwidth}{!}{%
				\begin{tabular}{@{}lrccccccccc@{}}
					\toprule
					& & \multicolumn{4}{c}{\textbf{LOLH}} & \multicolumn{2}{c}{\textbf{EENS}} & \multicolumn{3}{c}{\textbf{\rtwo{Daily-peak} LOLE}} \\
					\cmidrule(lr){3-6}\cmidrule(lr){7-8}\cmidrule(lr){9-11}
					\textbf{LOLH band [h/yr]} & $n$ & Greedy & Risk & Foresight & Outage-aware & Foresight & Outage-aware & Greedy & Risk & Foresight \\
					\midrule
					$<$0.1 & 109 & $-$5 & $-$5 & $-$58 & $-$82 & $-$61 & $-$72 & $-$1 & $-$16 & $-$79 \\
					0.1--0.95 & 757 & $-$5 & $-$16 & $-$50 & $-$77 & $-$54 & $-$64 & $-$1 & $-$22 & $-$73 \\
					0.95--9.5 (near standard) & 1617 & $-$4 & $-$21 & $-$44 & $-$71 & $-$48 & $-$57 & $-$1 & $-$8 & $-$68 \\
					9.5--30 & 1173 & $-$4 & $-$17 & $-$39 & $-$66 & $-$43 & $-$51 & $-$1 & $-$2 & $-$63 \\
					$>$30 & 344 & $-$3 & $-$8 & $-$23 & $-$55 & $-$25 & $-$40 & $-$1 & $-$2 & $-$46 \\
					\midrule
					All & 4000 & $-$4 & $-$17 & $-$42 & $-$70 & $-$46 & $-$55 & $-$1 & $-$6 & $-$66 \\
					\bottomrule
			\end{tabular}}
		\end{table}

		\textit{Risk threshold.} With $\varepsilon=3.4\times10^{-4}$, charging alone raises LOLH by a median of 0.06\,h/yr (95th percentile 0.27\,h/yr, maximum 0.66\,h/yr) on 1000 test scenarios, and \rthree{storage increases LOLH} in only 0.1\% of scenarios. With $\varepsilon=10^{-3}$, which corresponds to 8.8\,h/yr, the charging increment doubles (median 0.13\,h/yr, maximum 1.7\,h/yr), storage increases LOLH in 2.1\% of scenarios, and the median \rthree{risk-aware} reduction falls from 17\% to 15\%; with $\varepsilon=3\times10^{-3}$ it falls to 11\%. A smaller threshold, $10^{-4}$, gives practically the same reduction with a smaller charging increment. Daily foresight is insensitive to $\varepsilon$ (median reduction 42--44\%).
	\end{revblock}

	\subsection{Prediction Performance}
	\label{subsec:perf}

	Table~\ref{tab:performance} summarises performance \rev{on the independent test set}.
	Model~A achieves $R^2=\rev{0.994}$ and $\rev{0.992}$ \rev{for LOLH and EENS under greedy dispatch} with bootstrap
	95\% CIs \rev{$[0.993,0.995]$ and $[0.991,0.993]$, and RMSE of 0.067 and 0.082 log units: the median error is 6--7\% and 95\% of predictions lie within a factor of 1.41--1.54.}
	\rev{\red{For the load-based rules,} the errors are larger near the standard, where the decisions are made: in the 0.95--9.5\,h/yr band the LOLH RMSE \rthree{under greedy dispatch} is \rthree{0.076} and the 95th-percentile error a factor of 1.52. Errors grow with the effect of storage on the target and are largest for the outage-aware targets (0.131\red{; 0.126 near the standard}), whose labels carry Monte Carlo noise (median coefficient of variation 6\% in EENS) and which have 3000 rather than 10000 training scenarios.} \rtwo{A coefficient of variation of 6\% corresponds to about 0.026 log units, so the label noise accounts for only a small part of the outage-aware RMSE of 0.131--0.157; most of the difference to the load-based targets is more likely due to the smaller training set.}
	The 5-fold CV \rev{RMSE on the training set differs from the test RMSE by} \red{at most 0.010 for every target, so the cross-validation estimate is representative of the test error}.

	\begin{table}[htbp]
		\centering
		\caption{\rev{Model~A on the independent test set ($N=2000$; outage-aware: chronological test set, $N=1000$). RMSE in $\log_{10}$ units with bootstrap 95\% interval; \rtwo{MAE in $\log_{10}$ units;} median and P95 of the multiplicative error $10^{|\hat{y}-y|}$; $\times2$: share within a factor of two; near std.: band 0.95--9.5\,h/yr; CV: 5-fold RMSE on the training set.}}
		\label{tab:performance}
		\begin{revblock}
			\resizebox{\textwidth}{!}{%
				\begin{tabular}{@{}llcccccccc@{}}
					\toprule
					\textbf{Dispatch} & \textbf{Index} & $R^2$ & \textbf{RMSE [95\% CI]} & \rtwo{\textbf{MAE}} & \textbf{Median} & \textbf{P95} & $\times2$ [\%] & \textbf{Near std.\ RMSE} & \textbf{CV RMSE} \\
					\midrule
					\multirow{3}{*}{No storage} & LOLH & 0.994 & 0.066 [0.062,\,0.070] & \rtwo{0.042} & 1.06 & 1.41 & 99.8 & 0.075 & 0.071 \\
					& LOLE & 0.995 & 0.057 [0.053,\,0.060] & \rtwo{0.037} & 1.05 & 1.34 & 99.9 & 0.064 & 0.060 \\
					& EENS & 0.992 & 0.081 [0.077,\,0.087] & \rtwo{0.050} & 1.07 & 1.55 & 99.1 & 0.092 & 0.087 \\[3pt]
					\multirow{3}{*}{Greedy} & LOLH & 0.994 & 0.067 [0.063,\,0.071] & \rtwo{0.043} & 1.06 & 1.41 & 99.7 & \rthree{0.076} & 0.072 \\
					& LOLE & 0.995 & 0.057 [0.053,\,0.060] & \rtwo{0.037} & 1.06 & 1.33 & 99.9 & 0.064 & 0.061 \\
					& EENS & 0.992 & 0.082 [0.077,\,0.087] & \rtwo{0.051} & 1.07 & 1.54 & 99.1 & 0.092 & 0.088 \\[3pt]
					\multirow{3}{*}{Risk-aware} & LOLH & 0.993 & \rthree{0.071} [0.067,\,0.076] & \rtwo{0.046} & 1.06 & 1.46 & 99.5 & \rthree{0.081} & 0.078 \\
					& LOLE & 0.995 & 0.063 [0.059,\,0.067] & \rtwo{0.041} & 1.06 & 1.38 & 99.8 & 0.074 & 0.069 \\
					& EENS & 0.992 & 0.087 [0.082,\,0.092] & \rtwo{0.054} & 1.07 & 1.60 & 98.7 & 0.099 & 0.094 \\[3pt]
					\multirow{3}{*}{Daily foresight} & LOLH & 0.992 & 0.083 [0.078,\,0.088] & \rtwo{0.054} & 1.08 & 1.56 & 99.1 & 0.092 & 0.089 \\
					& LOLE & 0.993 & 0.078 [0.074,\,0.083] & \rtwo{0.052} & 1.08 & 1.50 & 99.3 & 0.086 & 0.085 \\
					& EENS & 0.990 & 0.100 [0.094,\,0.106] & \rtwo{0.062} & 1.08 & 1.74 & 97.5 & 0.111 & 0.108 \\[3pt]
					\multirow{2}{*}{Outage-aware} & LOLH & 0.982 & 0.131 [0.119,\,0.146] & \rtwo{0.088} & 1.15 & 1.83 & 97.2 & 0.126 & 0.123 \\
					& EENS & 0.977 & 0.157 [0.141,\,0.176] & \rtwo{0.103} & 1.17 & 2.04 & 94.4 & 0.147 & 0.147 \\
					\bottomrule
			\end{tabular}}
		\end{revblock}
	\end{table}

\begin{figure}[htbp]
		\centering
		\includegraphics[width=0.85\textwidth]{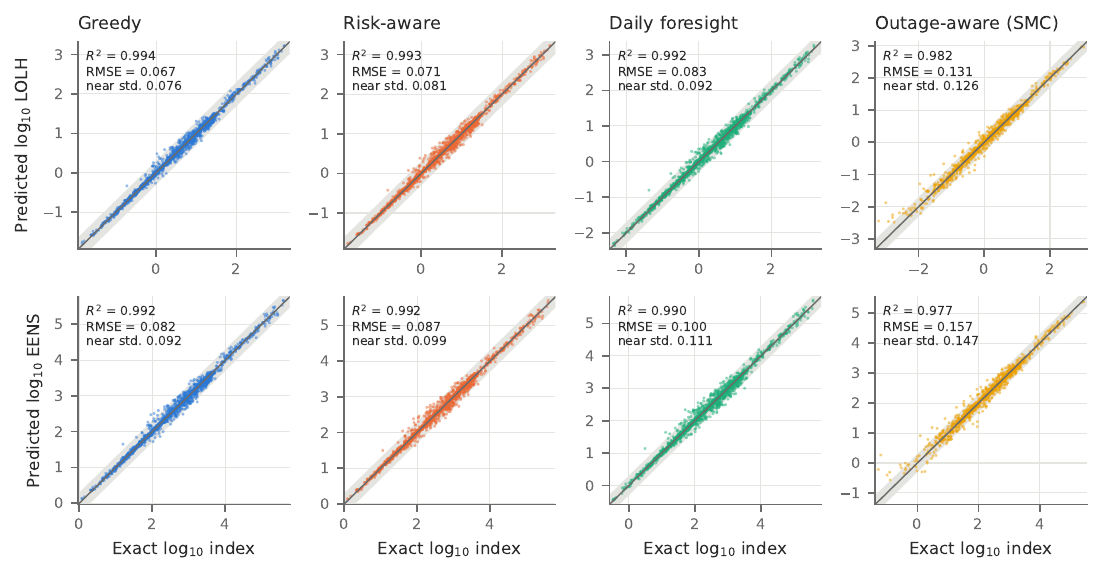}
		\caption{Parity plots for Model~A \rev{for LOLH (top) and EENS (bottom) under the four dispatch rules (independent test set; outage-aware: chronological test set).}
			Shaded \rev{band: within a factor of two of the exact value; annotations: $R^2$, RMSE and near-standard RMSE}.}
		\label{fig:parity}
	\end{figure}

	Parity plots (Fig.~\ref{fig:parity}) show tight scatter
	along the diagonal \rev{over five orders of magnitude of LOLH and six of EENS}, with most points within the \rev{factor-of-two band}.
	Mean residuals are \rev{$-0.002$}~log units\rthree{,} which is
	physically negligible\rev{, and the bias is at most 0.02 log units in every adequacy band; in the 9.5--30\,h/yr band the surrogate underestimates slightly (2--5\%)}.

	EENS$_{\log}$ is predicted marginally less accurately than
	\rev{LOLH}$_{\log}$ ($R^2=\rev{0.992}$ vs $\rev{0.994}$; RMSE $\rev{0.082}$ vs
	$\rev{0.067}$).
	This is consistent with the structural difference between the two indices: EENS integrates the full magnitude of the energy deficit over the load-duration curve and spans a wider \rev{range}, whereas \rev{LOLH} measures only the frequency of threshold crossing. \rev{\rtwo{Daily-peak} LOLE, which depends on 365 daily peaks rather than 8760 hours, is predicted most accurately (RMSE 0.057--0.078).}

	\begin{revblock}
		\textit{Compliance classification.} Table~\ref{tab:compliance} reports the compliance decisions. The test sets are not dominated by one class (\rtwo{39}--62\% compliant for 3\,h/yr), \rthree{and the} balanced accuracy is 97.0--97.8\% for the 3\,h/yr standard, 93.5--97.6\% for 8\,h/yr and 97.3--99.0\% for 0.1\,day/yr\red{ (all rules evaluated; Table~\ref{tab:compliance} lists a subset)}. The false-pass rate is 1.4--4.0\% for 3\,h/yr. Requiring the predicted index to lie below the threshold divided by 1.5 reduces false passes to at most 0.5\% at a recall of 72--\rtwo{89}\%: a scenario passed with this margin almost certainly complies, while borderline scenarios should be confirmed by a COPT evaluation. The 0.1\,day/yr standard is met by only 17--35\% of the test scenarios, so its balanced accuracy is the more meaningful figure.
	\end{revblock}

	\begin{table}[htbp]
		\centering
		\begin{revblock}
			\caption{Compliance classification on the independent test set (outage-aware: chronological test set). Compl.: share of compliant scenarios; Majority: accuracy of always predicting the majority class; FP: false-pass rate; $\times1.5$: with the conservative margin (FP rate / recall).}
			\label{tab:compliance}
			\resizebox{\textwidth}{!}{%
				\begin{tabular}{@{}llccccccc@{}}
					\toprule
					\textbf{Standard} & \textbf{Dispatch} & \textbf{Compl.\ [\%]} & \textbf{Majority [\%]} & \textbf{Bal.\ acc.\ [\%]} & $F_1$ & \textbf{PR-AUC} & \textbf{FP [\%]} & $\times1.5$: \textbf{FP / recall [\%]} \\
					\midrule
					\multirow{5}{*}{LOLH $\le$ 3\,h/yr} & No storage & 39.4 & \rtwo{60.6} & 97.7 & 0.971 & 0.996 & 1.9 & 0.1 / 81 \\
					& Greedy & 40.1 & 59.9 & 97.6 & 0.972 & 0.996 & 1.8 & 0.1 / 82 \\
					& Risk-aware & 45.1 & 54.9 & 97.8 & 0.977 & 0.997 & 1.4 & 0.0 / 82 \\
					& Daily foresight & 51.9 & 51.9 & 97.5 & 0.976 & 0.997 & 3.3 & 0.5 / 85 \\
					& Outage-aware & 62.4 & 62.4 & 97.0 & 0.978 & 0.998 & 4.0 & 0.3 / 88 \\[3pt]
					\multirow{2}{*}{LOLH $\le$ 8\,h/yr} & Greedy & 60.1 & 60.1 & 97.2 & 0.978 & 0.998 & 3.6 & 0.0 / 87 \\
					& Daily foresight & 71.0 & 71.0 & 96.5 & 0.981 & 0.999 & 5.5 & 0.2 / 89 \\[3pt]
					\multirow{2}{*}{\rtwo{Daily-peak} LOLE $\le$ 0.1\,day/yr} & Greedy & 17.4 & 82.6 & 99.0 & 0.980 & 0.997 & 0.5 & 0.0 / 72 \\
					& Daily foresight & 34.5 & 65.5 & 97.3 & 0.961 & 0.995 & 2.6 & 0.1 / 82 \\
					\bottomrule
			\end{tabular}}
		\end{revblock}
	\end{table}

\begin{figure}[htbp]
		\centering
		\includegraphics[width=0.95\textwidth]{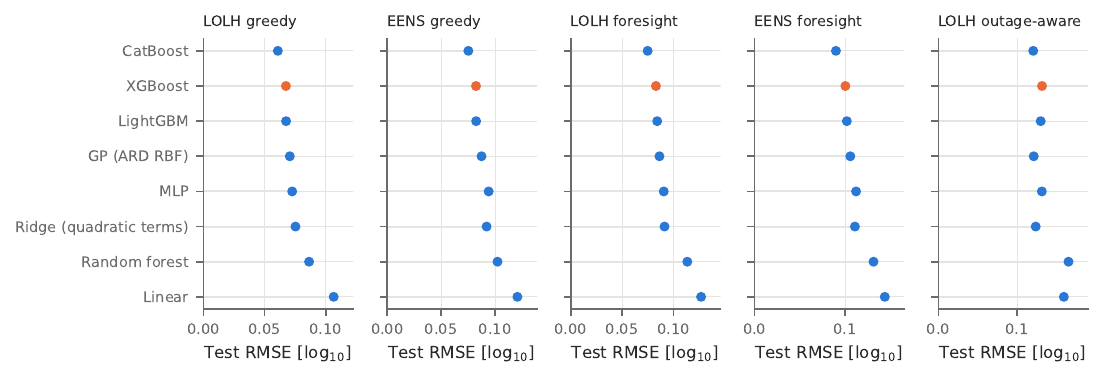}
		\caption{\rev{Test RMSE of eight models for five targets (XGBoost in orange).}}
		\label{fig:baselines}
	\end{figure}

	\begin{revblock}
		\textit{Comparison with alternative models.} Table~\ref{tab:baselines} and Fig.~\ref{fig:baselines} compare XGBoost with seven alternatives, all trained on the same data with the same tuning budget. CatBoost is the most accurate model, with an RMSE \red{8--10\%} below that of XGBoost (paired bootstrap intervals exclude zero for every target), and XGBoost and LightGBM are indistinguishable (differences of 0.1--1.6\%\rtwo{, with intervals that include zero}). \rtwo{Relative to the RMSE of each alternative,} XGBoost is more accurate than the Gaussian process by 4--6\%, the multilayer perceptron by 7--\rtwo{12}\%, quadratic ridge regression by 9--11\%, the RF by 19--27\% and linear regression by 30--37\%. For the outage-aware target, trained on 3000 noisier labels, CatBoost, the Gaussian process and ridge regression are 6--9\% more accurate than XGBoost. The indices are therefore close to a smooth function of the features in log space, and the gains of GB over smooth models are moderate\rtwo{; the Gaussian process, the closest smooth competitor, took 150--430\,s to train against seconds for the tree ensembles (Section~\ref{subsec:model} gives the reasons for retaining XGBoost)}. The compliance decisions differ less than the RMSE: the balanced accuracy for 3\,h/yr is 97.5--97.9\% for the four best models.
	\end{revblock}

	\begin{table}[htbp]
		\centering
		\begin{revblock}
			\caption{Test RMSE in log units ($R^2$ in brackets) of models trained on the same scenarios with 20 random configurations and 3-fold CV each.}
			\label{tab:baselines}
			\resizebox{\textwidth}{!}{%
				\begin{tabular}{@{}lccccc@{}}
					\toprule
					\textbf{Model} & \textbf{LOLH, greedy} & \textbf{EENS, greedy} & \textbf{LOLH, foresight} & \textbf{EENS, foresight} & \textbf{LOLH, outage-aware} \\
					\midrule
					Linear regression & 0.107 (0.985) & 0.121 (0.983) & 0.127 (0.982) & 0.144 (0.980) & 0.159 (0.973) \\
					Ridge, quadratic terms & 0.075 (0.992) & 0.092 (0.990) & 0.091 (0.991) & 0.111 (0.988) & 0.123 (0.984) \\
					Random forest & 0.086 (0.990) & 0.102 (0.988) & 0.114 (0.985) & 0.131 (0.984) & 0.165 (0.971) \\
					Multilayer perceptron & 0.073 (0.993) & 0.094 (0.990) & 0.091 (0.991) & 0.112 (0.988) & 0.131 (0.982) \\
					Gaussian process & 0.071 (0.993) & 0.087 (0.991) & 0.086 (0.992) & 0.106 (0.989) & 0.121 (0.985) \\
					LightGBM & 0.068 (0.994) & 0.082 (0.992) & 0.084 (0.992) & 0.102 (0.990) & 0.130 (0.982) \\
					\textbf{CatBoost} & \textbf{0.061 (0.995)} & \textbf{0.075 (0.994)} & \textbf{0.075 (0.994)} & \textbf{0.090 (0.992)} & \textbf{0.120 (0.985)} \\
					XGBoost & 0.067 (0.994) & 0.082 (0.992) & 0.083 (0.992) & 0.100 (0.990) & 0.131 (0.982) \\
					\bottomrule
			\end{tabular}}
		\end{revblock}
	\end{table}

	\noindent\textit{Computational efficiency\rthree{.}} The practical motivation for the surrogate is inference speed. Generating one scenario includes constructing the conventional and wind COPTs, convolving them, dispatching the BESS, and iterating the reliability calculation over all 8760 hourly load values. \rev{On an Intel Core i9-13900K (MATLAB R2024b, one core per scenario) this takes 9.6\,ms for the COPT and the no-storage indices and 35\,ms for a complete scenario with three dispatch rules, and a chronological simulation takes 21.9\,s. Hyperparameter search and fit of XGBoost take 8--9\,s per target (\red{comparison budget:} 20 configurations, 3-fold CV, 32 threads).} \rtwo{Because a complete COPT scenario produces all twelve load-based indices, the surrogate is timed in the same way, with all twelve models (three indices, four cases), on one thread and with model loading excluded: it takes 1.2\,ms for a single scenario and 65\,$\mu$s per scenario in a batch of 2000, which is 29 and 536 times faster than a complete COPT scenario. The two outage-aware models take 5.8\,$\mu$s per scenario in a batch, $3.7\times10^{6}$ times faster than the chronological simulation. The COPT and simulation run in MATLAB and the surrogates in Python on the same computer, so these ratios compare implementations as well as methods.} \rev{COPT scenarios are independent and can be evaluated in parallel; the speed of the surrogate is decisive mainly for chronological evaluation and very large scenario sets.} The one-time training cost (hyperparameter search plus final fit) is paid off across all subsequent evaluations\rthree{; it is small compared with simulating the chronological training set (about 18 core-hours)}.

	\subsection{Feature Importance}
	\label{subsec:shap_results}

	\subsubsection{SHAP Rankings}

\begin{figure}[htbp]
		\centering
		\includegraphics[width=0.9\textwidth]{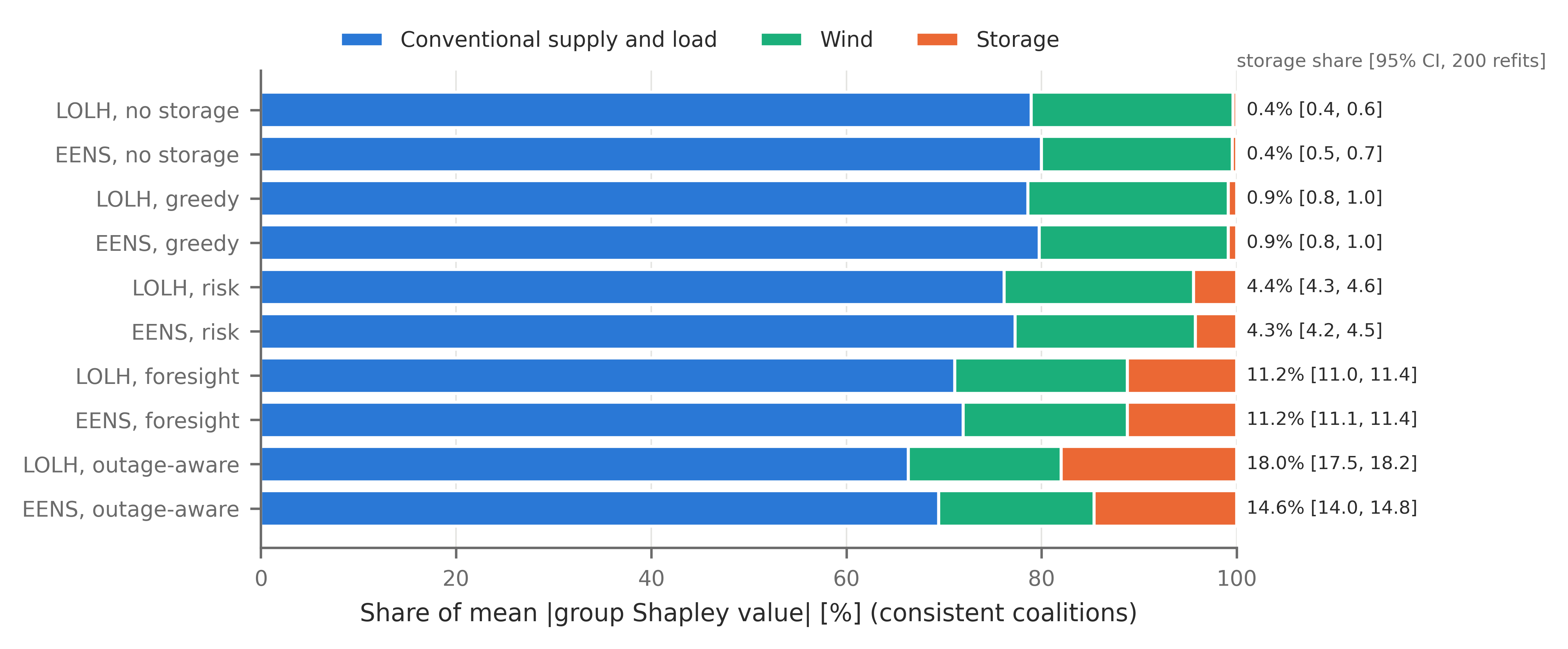}
		\caption{\rev{Exact interventional group Shapley shares of Model~A \rtwo{with physically consistent coalitions} (300 test scenarios, 200 background scenarios). Right: storage share with retraining-bootstrap 95\% interval\rtwo{ (200 retrainings)}.}}
		\label{fig:shap}
	\end{figure}

	Figure~\ref{fig:shap} shows \rev{the exact interventional group Shapley values} for Model~A\rtwo{, computed with physically consistent coalitions}. \rev{Conventional supply and load carry 66--80\% of the attribution, wind 16--21\%, and storage between 0.4\% (no storage) and 18\% (outage-aware dispatch); the retraining-bootstrap intervals are narrow (typically $\pm0.2$ percentage points)\rtwo{, and resampling the explained and background scenarios widens them to about $\pm1.8$ points for the conventional share. The consistent coalitions change the shares by at most 0.4 points relative to coalitions formed at feature level, so the cross-group dependence through \textit{WindLoadRatio} has little effect on the conclusions}. Within the groups, the path-dependent TreeSHAP shares for LOLH under greedy dispatch are 63.4\% for \textit{ConvLoadRatio}, 6.9\% for \textit{ConvAvailRatio} and 0.6\% for \textit{LoadScale}; 12.7\% for \textit{WindLoadRatio}, 5.1\% for \textit{WindSD}, 4.9\% for \textit{WindMu}, 4.5\% for \textit{CapacityFactor} and 0.6\% for \textit{WindRatedMW}; the interventional shares differ by at most \rtwo{1.6} percentage points. The split within a group is not physically meaningful: \textit{ConvLoadRatio} contains \textit{LoadScale}, and \textit{CapacityFactor} is a deterministic function of \textit{WindMu} and \textit{WindSD} ($r=0.99$ with \textit{WindMu}), so the surrogate can use either; this is why the group shares are the quantity interpreted here.} \red{The group values are not the sums of the individual shares (70.9\% for the conventional and \rtwo{27.9}\% for the wind features under greedy dispatch), because with interacting and dependent features the Shapley value of a group differs from the sum of the values of its members.}

	\subsubsection{\red{Direction of Effects}: \rev{SHAP Directions} and Correlations}

	\rev{Table~\ref{tab:corr} compares the correlations of each feature with the targets \rthree{against} the direction of its SHAP effect (rank correlation between feature value and SHAP value, with retraining-bootstrap interval).} High \textit{WindLoadRatio} produces large negative SHAP values, \red{indicating} that high wind penetration suppresses \rev{LOLH}\rthree{,} which is consistent with classical adequacy theory. High \textit{WindSD} produces positive SHAP, indicating \rthree{that} greater wind variability \rev{at a given mean speed} increases reliability risk. \rev{Its marginal} correlation with \rev{LOLH}$_{\log}$ is \rev{nevertheless negative ($r=-0.055$), because higher standard deviations occur together with higher mean speeds; the SHAP attribution separates the two effects, whereas the correlation mixes them.} \textit{ConvLoadRatio} shows negative SHAP at high values (larger conventional margin reduces risk); \rev{\textit{LoadScale}} shows positive SHAP at high values (higher demand increases
	risk). \rev{\textit{WindRatedMW} has a positive direction ($+0.44$\rtwo{; bootstrap interval 0.34--0.56}): once \textit{WindLoadRatio} fixes the mean wind output, a larger rated capacity implies a lower capacity factor. The BESS features have no detectable correlation with the targets ($|r|\le0.010$, $p\ge0.32$), because the storage effect is small relative to the variation between scenarios, yet larger storage energy has a consistently negative SHAP direction; under greedy dispatch the directions of storage power and efficiency are not significant (intervals spanning zero).} \rtwo{For \textit{LoadScale} and \textit{StorageEnergyMWh} the full-sample value lies outside the bootstrap interval. Both carry \rthree{at most} 0.6\% of the attribution and share their information with stronger features (\textit{ConvLoadRatio}, and storage power and duration), so the full-sample model and the retrained models split this small effect differently.}

	\begin{table}[htbp]
		\centering
		\caption{Pearson ($r$) and Spearman ($\rho$) correlations\rev{ with the greedy-dispatch targets ($N=10000$), and SHAP direction for LOLH (independent test set)\rtwo{: full-sample model, and median with 95\% interval over 200 retrained models}.}}
		\label{tab:corr}
		\resizebox{\textwidth}{!}{%
			\begin{tabular}{@{}llcccccc@{}}
				\toprule
				\textbf{Feature} & \textbf{Type}
				& \multicolumn{2}{c}{\rev{\textbf{LOLH}$_{\log}$}}
				& \multicolumn{2}{c}{\textbf{EENS}$_{\log}$} & \multicolumn{2}{c}{\rev{\textbf{SHAP direction}}} \\
				\cmidrule(lr){3-4}\cmidrule(lr){5-6}\cmidrule(lr){7-8}
				& & $r$ & $\rho$ & $r$ & $\rho$ & \rtwo{Full sample} & \rtwo{Bootstrap [95\% interval]} \\
				\midrule
				\textit{ConvLoadRatio}   & Shared & \rev{$-$0.959} & \rev{$-$0.949} & \rev{$-$0.963} & \rev{$-$0.954} & \rtwo{$-$1.00} & \rtwo{$-$1.00 [$-$1.00,\,$-$1.00]} \\
				\rev{\textit{LoadScale}} & Shared & \rev{$+$0.707} & \rev{$+$0.694} & \rev{$+$0.724} & \rev{$+$0.715} & \rtwo{$+$0.43$^\ddagger$} & \rtwo{$+$0.59 [$+$0.44,\,$+$0.74]} \\
				\textit{ConvAvailRatio}  & Shared & \rev{$-$0.470} & \rev{$-$0.409} & \rev{$-$0.454} & \rev{$-$0.389} & \rtwo{$-$0.85} & \rtwo{$-$0.86 [$-$0.87,\,$-$0.84]} \\
				\textit{WindLoadRatio}   & Shared & \rev{$-$0.225} & \rev{$-$0.191} & \rev{$-$0.211} & \rev{$-$0.175} & \rtwo{$-$1.00} & \rtwo{$-$1.00 [$-$1.00,\,$-$1.00]} \\
				\textit{WindMu}          & Shared & \rev{$-$0.104} & \rev{$-$0.088} & \rev{$-$0.092} & \rev{$-$0.074} & \rtwo{$-$0.88} & \rtwo{$-$0.88 [$-$0.90,\,$-$0.85]} \\
				\textit{CapacityFactor}  & Shared & \rev{$-$0.103} & \rev{$-$0.087} & \rev{$-$0.090} & \rev{$-$0.073} & \rtwo{$-$0.77} & \rtwo{$-$0.80 [$-$0.85,\,$-$0.73]} \\
				\textit{WindRatedMW}     & Shared & \rev{$-$0.081}\rthree{$^\dagger$} & \rev{$-$0.068} & \rev{$-$0.070}\rthree{$^\dagger$} & \rev{$-$0.055} & \rtwo{$+$0.44} & \rtwo{$+$0.45 [$+$0.34,\,$+$0.56]} \\
				\textit{WindSD}          & Shared & \rev{$-$0.055}$^\dagger$ & \rev{$-$0.048} & \rev{$-$0.048}$^\dagger$ & \rev{$-$0.040} & \rtwo{$+$0.96} & \rtwo{$+$0.96 [$+$0.95,\,$+$0.96]} \\[3pt]
				\textit{StorageEfficiency}& BESS & \rev{$-$0.002} & \rev{$-$0.004} & \rev{$-$0.001} & \rev{$-$0.004} & \rtwo{$-$0.03} & \rtwo{$-$0.06 [$-$0.37,\,$+$0.29]} \\
				\textit{StorageRatedMW}  & BESS & \rev{$-$0.004} & \rev{$-$0.006} & \rev{$-$0.003} & \rev{$-$0.005} & \rtwo{$+$0.16} & \rtwo{$-$0.03 [$-$0.39,\,$+$0.32]} \\
				\textit{StorageEnergyMWh}& BESS & \rev{$-$0.009} & \rev{$-$0.010} & \rev{$-$0.008} & \rev{$-$0.008} & \rtwo{$-$0.96$^\ddagger$} & \rtwo{$-$0.90 [$-$0.94,\,$-$0.79]} \\
				\rev{\textit{StorageDuration}}& BESS & \rev{$-$0.010} & \rev{$-$0.012} & \rev{$-$0.009} & \rev{$-$0.011} & \rtwo{$-$0.77} & \rtwo{$-$0.75 [$-$0.86,\,$-$0.53]} \\
				\bottomrule
		\end{tabular}}
		\smallskip\noindent\footnotesize
		$^\dagger$\rev{\rthree{C}orrelation and SHAP direction have opposite signs. BESS correlations: $p\ge0.32$.} \rtwo{$^\ddagger$Full-sample value outside the bootstrap interval.}
	\end{table}

\begin{figure}[htbp]
		\centering
		\includegraphics[width=0.9\textwidth]{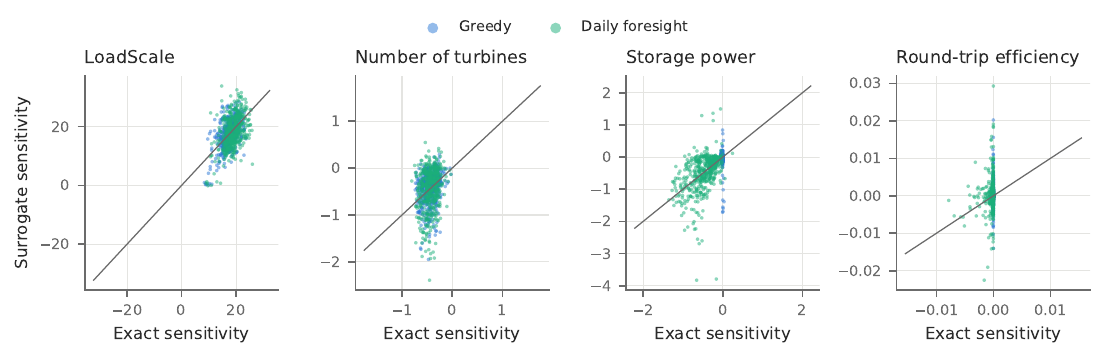}
		\caption{\rev{Exact (finite-difference) versus surrogate sensitivities of $\log_{10}$LOLH to four inputs on 500 test scenarios, greedy and daily-foresight dispatch.}}
		\label{fig:fd}
	\end{figure}

	\begin{revblock}
		\subsubsection{Comparison with Exact Sensitivities}

		Table~\ref{tab:fd} and Fig.~\ref{fig:fd} compare the surrogate's sensitivities with the exact finite-difference sensitivities of the COPT model on 500 test scenarios. \red{For load, mean wind speed and turbine count the exact sensitivities have the expected sign in every scenario: LOLH rises with load (elasticity $\partial\log_{10}\mathrm{LOLH}/\partial\log_{10}x$ of 17--19) and falls with mean wind speed ($-1.6$) and turbine count ($-0.43$); it falls with the Weibull shape in 94\% of scenarios.} Storage power and duration lower LOLH in 95--100\% of scenarios, strongly under daily foresight ($-0.44$) and weakly under greedy dispatch ($-0.01$ and $-0.03$)\rthree{. Both perturbations change the energy capacity by the same 5\% (power is moved with the duration fixed, duration with the power fixed), so under daily foresight, where the energy that can be shifted each day is the binding constraint, the two elasticities are almost equal; under greedy dispatch more power deepens the reduction in the same few peak hours, whereas a longer duration extends it to more of them, which matters more for LOLH ($-0.034$ against $-0.011$)}. Round-trip efficiency has practically no effect: a change of 0.01 changes $\log_{10}$LOLH by less than 0.002 in 95\% of scenarios, because the charging energy is rarely the binding constraint, and its effect is never positive. The surrogate reproduces the median sensitivity to load within 3\%, to mean wind speed and turbine count within 8--\rtwo{17}\% and to the Weibull shape within about 25\%, and under daily foresight the storage sensitivities within about 17\%; it agrees in sign with the exact sensitivity in 81--100\% of scenarios, except for the very small effect of storage power under greedy dispatch (66\%). Scenario by scenario the agreement is weaker (rank correlations 0.2--0.6): a tree ensemble is piecewise constant, so its local finite differences are noisy even when its average response is right.
	\end{revblock}

	\begin{table}[htbp]
		\centering
		\begin{revblock}
			\caption{Exact (COPT, finite differences) and surrogate sensitivities of $\log_{10}$LOLH on 500 test scenarios: medians (elasticities; efficiency per 0.01) and sign agreement (scenarios with $|$exact$|>10^{-3}$).}
			\label{tab:fd}
			\begin{tabular}{@{}lcccccc@{}}
				\toprule
				& \multicolumn{3}{c}{\textbf{Greedy}} & \multicolumn{3}{c}{\textbf{Daily foresight}} \\
				\cmidrule(lr){2-4}\cmidrule(lr){5-7}
				\textbf{Input} & \textbf{Exact} & \textbf{Surrogate} & \textbf{Sign [\%]} & \textbf{Exact} & \textbf{Surrogate} & \textbf{Sign [\%]} \\
				\midrule
				LoadScale & $+$17.3 & $+$17.1 & 100 & $+$18.9 & $+$18.3 & 100 \\
				Mean wind speed & $-$1.62 & $-$1.49 & 96 & $-$1.66 & $-$1.42 & 90 \\
				Weibull shape & $-$0.67 & $-$0.49 & 85 & $-$0.71 & $-$0.55 & 81 \\
				Number of turbines & $-$0.43 & $-$0.36 & 96 & \rtwo{$-$0.44} & \rtwo{$-$0.36} & 88 \\
				Storage power & $-$0.011 & $-$0.011 & 66 & \rtwo{$-$0.44} & \rtwo{$-$0.36} & 87 \\
				Storage duration & $-$0.034 & $-$0.035 & 82 & \rtwo{$-$0.43} & \rtwo{$-$0.36} & 91 \\
				Round-trip efficiency & 0.000 & 0.000 & --- & 0.000 & 0.000 & --- \\
				\bottomrule
			\end{tabular}
		\end{revblock}
	\end{table}

	Taken together, the SHAP rankings, \rev{directions and exact sensitivities show that the surrogate is consistent with adequacy physics}: the data-driven model has \rev{recovered the hierarchy} that classical adequacy theory prescribes, i.e., \rev{conventional
		margin and wind penetration} are the primary drivers, \rtwo{higher demand raises the risk,} and wind variability is a tail-risk contributor. \rev{This is a consistency check of the surrogate rather than a validation of the physics, which rests on the COPT and chronological models.} \rtwo{Section~\ref{subsec:consistency} shows that the check would fail for a dataset with the feature--label mismatch described in Section~\ref{subsec:wind}.}

	\subsection{BESS Marginal Contribution}
	\label{subsec:bess_results}


	Table~\ref{tab:bess_marginal} and Fig. 9b quantify the marginal contribution of the four BESS features.
	\rev{For the no-storage control and for greedy dispatch, adding them changes the RMSE by less than 1\% and the difference is not significant ($p_{\mathrm{Holm}}=1$): the storage effect under greedy dispatch (4\% in LOLH) is \red{small relative to the model error}\rtwo{, and part of it is set by the discharge and charge fractions $\delta_d$ and $\delta_c$, which are not features}. Under risk-aware dispatch they reduce the RMSE of LOLH by 20.6\% (95\% CI 19.2--22.0\%), under daily foresight by 51.7\% (50.0--53.4\%) and under outage-aware dispatch by 55.7\% (54.1--57.4\%), all with $p_{\mathrm{Holm}}<0.001$. Equivalently, omitting the storage features multiplies the surrogate's error by 1.26, 2.07 and 2.26 for LOLH, and by 1.20, 1.92 and 1.73 for EENS.}

	\begin{table}[htbp]
		\centering
		\caption{BESS marginal contribution: \rthree{Model~A (12 features) vs Model~B (8 features)}\rev{, 15 random splits, Nadeau--Bengio corrected resampled $t$-test with Holm adjustment. Reduction: mean relative RMSE reduction [95\% CI]; ratio: RMSE$_8$/RMSE$_{12}$\rthree{; near std.: reduction in the near-standard band}.}}
		\label{tab:bess_marginal}
		\begin{revblock}
			\resizebox{\textwidth}{!}{%
			\begin{tabular}{@{}llccccc@{}}
				\toprule
				\textbf{Dispatch} & \textbf{Target} & \textbf{RMSE (12/8-feat)} & \textbf{Reduction [\%]} & \textbf{Ratio} & \textbf{Near std.\ [\%]} & $p_{\mathrm{Holm}}$ \\
				\midrule
				No storage (control) & LOLH & 0.070 / 0.070 & $-$0.7 [$-$1.9,\,0.6] & 0.99 & $-$0.5 & 1.0 \\
				& EENS & 0.086 / 0.085 & $-$0.7 [$-$2.1,\,0.6] & 0.99 & $-$0.5 & 1.0 \\[3pt]
				Greedy & LOLH & 0.071 / 0.071 & $-$0.1 [$-$1.1,\,0.9] & 1.00 & 0.0 & 1.0 \\
				& EENS & 0.087 / 0.087 & $-$0.3 [$-$1.5,\,0.9] & 1.00 & $-$0.3 & 1.0 \\[3pt]
				Risk-aware & LOLH & 0.077 / 0.097 & 20.6 [19.2,\,22.0] & 1.26 & 23.8 & $<$0.001 \\
				& EENS & 0.093 / 0.111 & 16.4 [14.6,\,18.2] & 1.20 & 19.5 & $<$0.001 \\[3pt]
				Daily foresight & LOLH & 0.089 / 0.183 & 51.7 [50.0,\,53.4] & 2.07 & 49.1 & $<$0.001 \\
				& EENS & 0.106 / 0.204 & 47.8 [46.1,\,49.5] & 1.92 & 45.8 & $<$0.001 \\[3pt]
				Outage-aware & LOLH & 0.123 / 0.278 & 55.7 [54.1,\,57.4] & 2.26 & 57.0 & $<$0.001 \\
				& EENS & 0.148 / 0.256 & 42.3 [40.2,\,44.3] & 1.73 & 44.9 & $<$0.001 \\
				\bottomrule
			\end{tabular}}
		\end{revblock}
	\end{table}

\begin{figure}[ht!]
		\centering
		\includegraphics[width=0.85\textwidth]{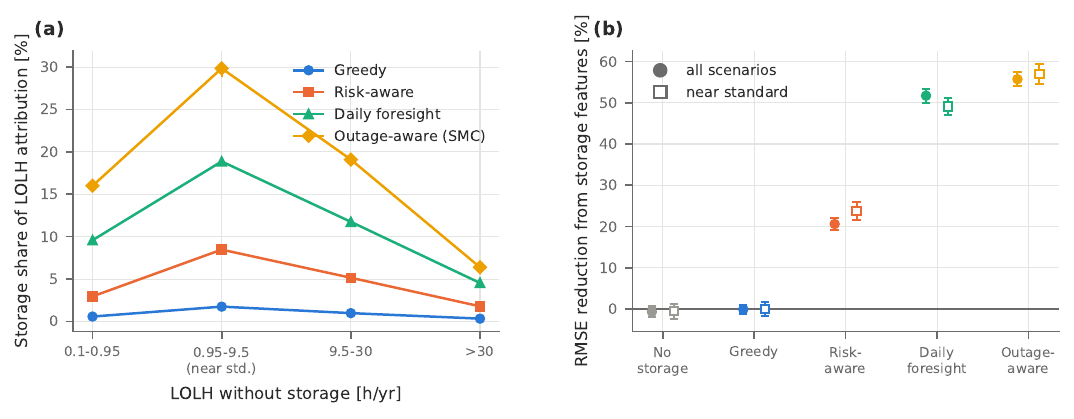}
		\caption{\rev{(a) Storage share of the group Shapley attribution for LOLH by LOLH without storage and dispatch rule\rtwo{ (consistent coalitions)}. (b) RMSE reduction \rthree{of LOLH} from adding the storage features (15 splits, corrected 95\% intervals; filled: all scenarios, open: near standard).}}
		\label{fig:bess}
	\end{figure}

	\rev{Figure~\ref{fig:bess}a breaks the storage share of the attribution down by adequacy band. It is largest near the standard: \rtwo{1.7\%} under greedy dispatch, \rtwo{8.5\%} under risk-aware dispatch, \rtwo{18.9\%} under daily foresight and \rtwo{29.8\%} under outage-aware dispatch, against 0.7\% for the no-storage control, and smaller both for very reliable systems and for systems above 30\,h/yr, where shortfalls are too frequent and deep for the battery. The attribution, the ablation and the physical effect of Table~\ref{tab:effect} thus tell the same story: the storage parameters matter to the surrogate as much as storage matters to adequacy, which depends first on the dispatch rule and second on \rthree{the adequacy level of the system}.}

	\subsection{Generalisation to BESS-Free Systems}
	\label{subsec:gen_bessfree}

	Model~B (8-feature, trained on BESS-inclusive data) is
	applied without retraining to the \rev{no-storage targets of the independent test set}.
	The model achieves $R^2=\rev{0.993}$ and $\rev{0.992}$ for
	\rev{LOLH}$_{\log}$ and EENS$_{\log}$ \rev{when trained on the greedy targets, underestimating the no-storage LOLH by a factor of only 1.05. Trained on the risk-aware and daily-foresight targets, it underestimates it by factors of 1.25 and 1.89 ($R^2=0.88$ for foresight).}
	\rev{A single trained surrogate can therefore be applied to systems with and without storage only when the storage effect is small, that is\rthree{,} under greedy dispatch. This is a consequence of the shift in the target distribution rather than a test of physical consistency.}

	\subsection{Generalisation \rev{to Shifted and External Datasets}}
	\label{subsec:gen_results}

\begin{figure}[htbp]
		\centering
		\includegraphics[width=0.85\textwidth]{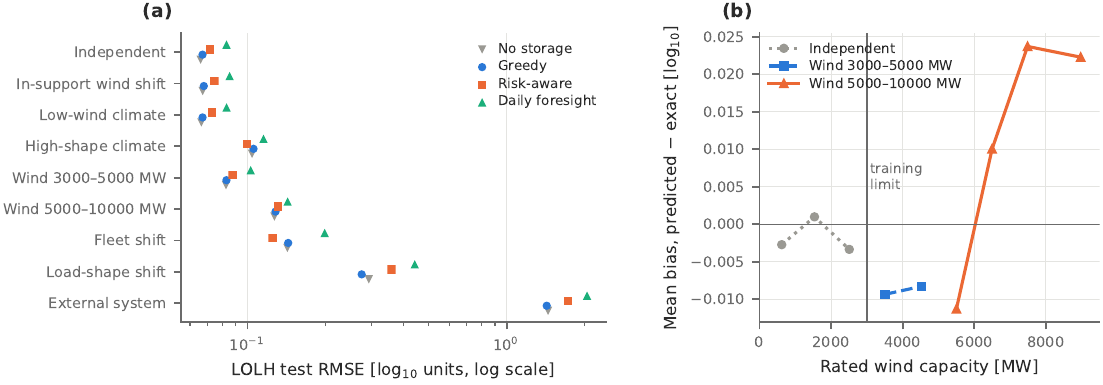}
		\caption{\rev{(a) LOLH RMSE of Model~A on the independent, shifted and external test sets (log scale). (b) Mean bias of the no-storage LOLH surrogate versus rated wind capacity; the vertical line marks the largest wind fleet in training.}}
		\label{fig:gen}
	\end{figure}

	\begin{revblock}
		Table~\ref{tab:gen} and Fig.~\ref{fig:gen} report Model~A, trained once on the training set, applied without retraining to the shifted test sets. The in-support wind shift leaves accuracy unchanged (LOLH RMSE 0.068 for greedy dispatch). The low-wind climate, with mean speeds of 3.5--5\,m/s below the training range, is predicted as accurately (0.067), because only 2\% of its scenarios fall outside the training range of any feature once the wind is expressed through \textit{CapacityFactor} and \textit{WindLoadRatio}. The high-shape climate ($k=3$--4) raises the RMSE to 0.105 with a positive bias of 0.056 (a 14\% overestimate). Beyond the training range of wind capacity the error grows steadily: 0.083 for 3000--5000\,MW and 0.128 for 5000--10000\,MW of wind, where LOLH still falls with additional wind (elasticity about $-0.4$); the \red{mean bias in any capacity band stays within $\pm$0.024 log units without storage (Fig.~\ref{fig:gen}b) and within $\pm$0.045 under daily foresight}, so the trees extrapolate the level reasonably but lose resolution. Compliance with the 3\,h/yr standard is still classified with a balanced accuracy of 95.6--97.2\% on all these sets.

		The surrogate does not transfer to other systems. On the scaled RBTS fleet, whose units are fewer and larger, the LOLH RMSE is 0.14 under greedy dispatch and 0.20 under daily foresight. With the RTS-GMLC load shape (load factor 0.523 instead of 0.615) the surrogate overestimates LOLH by a factor of 1.85 on average, and for the external RTS-GMLC system, which combines that load shape with a fleet of 93 small units, by a factor of about 18. The features describe the expected conventional margin but neither the dispersion of the available capacity, which for the RTS-GMLC fleet is less than half that of RTS-79 relative to peak load, nor the shape of the load-duration curve; both were constant in training. These errors are overestimates, so no non-compliant system is passed\red{ (0 false passes in either set)}, but \red{many} compliant systems are failed (\red{20\% and 91\%;} balanced accuracy 90\% and 55\%). Retraining on scenarios of the new system, with the same features and hyperparameters, restores the accuracy: \rthree{5-fold} cross-validation within each set gives LOLH RMSE 0.047 (RBTS), 0.075 (RTS-GMLC load) and 0.068 (RTS-GMLC system), with $R^2\ge0.99$. The method therefore transfers; a trained surrogate is specific to the fleet and load shape of its training data.
	\end{revblock}

	\begin{table}[htbp]
		\centering
		\begin{revblock}
			\caption{Model~A on independent, shifted and external test sets ($N=2000$ each). Out: share of scenarios outside the training range of at least one feature; RMSE in log units ($R^2$); bias: mean of $\hat{y}-y$; Bal.\ acc.: balanced accuracy for LOLH $\le3$\,h/yr, greedy; retrained: 5-fold CV within the set.}
			\label{tab:gen}
			\resizebox{\textwidth}{!}{%
				\begin{tabular}{@{}lcccccc@{}}
					\toprule
					\textbf{Test set} & \textbf{Out [\%]} & \textbf{LOLH, greedy} & \textbf{Bias} & \textbf{LOLH, foresight} & \textbf{Bal.\ acc.\ [\%]} & \textbf{Retrained} \\
					\midrule
					Independent & 0.3 & 0.067 (0.994) & $-$0.002 & 0.083 (0.992) & 97.6 & --- \\
					In-support wind shift & 0.3 & 0.068 (0.993) & $-$0.004 & 0.085 (0.991) & 97.1 & --- \\
					Low-wind climate & 2.1 & 0.067 (0.993) & $-$0.003 & 0.083 (0.992) & 97.2 & --- \\
					High-shape climate & 3.5 & 0.105 (0.986) & $+$0.056 & 0.115 (0.986) & 96.3 & --- \\
					Wind 3000--5000\,MW & 99.9 & 0.083 (0.990) & $-$0.007 & 0.103 (0.987) & 97.1 & --- \\
					Wind 5000--10000\,MW & 100 & 0.128 (0.976) & $+$0.015 & 0.143 (0.975) & 95.6 & --- \\
					Fleet shift (RBTS) & 43.0 & 0.143 (0.968) & $-$0.018 & 0.198 (0.945) & 96.9 & 0.047 (0.997) \\
					Load-shape shift (RTS-GMLC) & 0.2 & 0.275 (0.894) & $+$0.268 & 0.441 (0.793) & 89.8 & 0.075 (0.992) \\
					External system (RTS-GMLC) & 17.5 & 1.425 ($-$0.39) & $+$1.262 & 2.040 ($-$1.13) & 54.6 & 0.068 (0.997) \\
					\bottomrule
			\end{tabular}}
		\end{revblock}
	\end{table}

	\begin{revblock}
		\subsection{Effect of Inconsistent Wind Features}
		\label{subsec:consistency}

		To quantify the value of the consistency enforced in Section~\ref{subsec:wind}, the same scenarios and targets are used with two common inconsistencies introduced into the stored features of both training and test sets: (i) \emph{stale drought speeds}, where \rthree{\textit{WindMu}} and \rthree{\textit{WindSD}} keep their pre-drought values in drought scenarios, and (ii) \rtwo{a \emph{permuted capacity factor}, where \rthree{\textit{CapacityFactor}} (and hence \rthree{\textit{WindLoadRatio}}) is randomly permuted across scenarios, so that its marginal distribution is unchanged but it no longer belongs to the scenario's Weibull parameters (five permutations)}. Figure~\ref{fig:consist} shows the result for LOLH under greedy dispatch. Either inconsistency alone changes the overall RMSE little (0.067 to 0.068), because the remaining consistent wind features carry the same information. With both inconsistencies, nothing in the feature set describes a drought correctly: the overall RMSE rises by \rtwo{50}\% (to 0.100) and the RMSE on the 89 drought scenarios of the test set rises by a factor of \rtwo{4.3} (from 0.078 to \rtwo{0.337} log units, i.e.\rthree{,} from about 20\% to a factor of 2.2). The attribution is also distorted: with a \rtwo{permuted} capacity factor, \textit{WindLoadRatio} falls from 12.7\% to 0.2\% of the attribution and \textit{WindRatedMW} rises from 0.6\% to 8.9\%. \rtwo{\rthree{An independently drawn capacity factor}, $\mathcal{U}(0.05,0.65)$, gives the same result (RMSE 0.100, drought RMSE 0.340), although 19\% of its values lie outside the training range of the consistent capacity factor; the effect is therefore caused by the inconsistency, not by a change of distribution.} Consistency of the features with the indices is therefore a precondition for interpreting the attribution.

		\begin{figure}[htbp]
			\centering
			\includegraphics[width=0.85\textwidth]{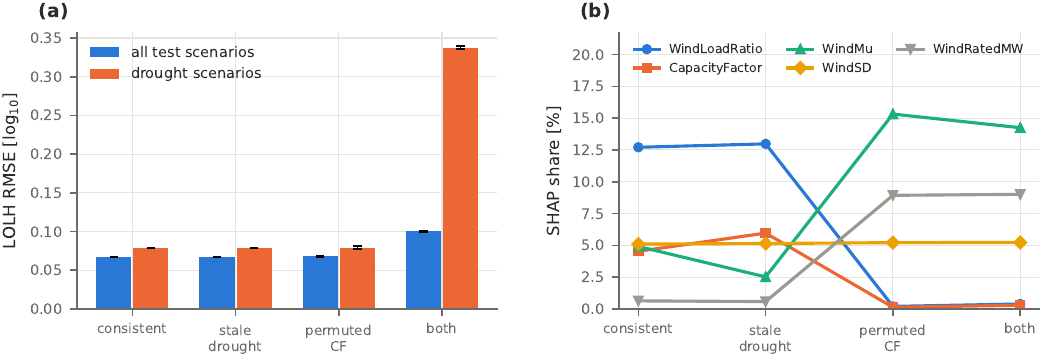}
			\caption{Effect of inconsistent wind features (LOLH, greedy dispatch, independent test set): (a) RMSE for all scenarios and for drought scenarios\rtwo{ (bars: range over five permutations)}; (b) SHAP share of the wind features.}
			\label{fig:consist}
		\end{figure}

		A model with a minimal set of eight features \rthree{(Model~C: \textit{ConvLoadRatio}, \textit{ConvAvailRatio}, \textit{WindLoadRatio}, \textit{WindSD} and the four storage features)} reaches an LOLH RMSE of 0.103 under greedy dispatch and 0.116 under daily foresight, against 0.067 and 0.083 for Model~A: the redundant wind features improve accuracy by about 30\% because they present the wind resource in several forms that the trees can use directly. The conclusions on the storage contribution do not depend on them: \rthree{under daily foresight the four storage features carry 12.1\% of the path-dependent TreeSHAP attribution in Model~C, against 10.8\% in Model~A, almost all of it through the storage energy (11.1\% and 10.0\%)}.
	\end{revblock}

	\section{Discussion}
	\label{sec:discussion}

	\subsection{Synthesis and Practical Implications}

	\rtwo{The results have four practical consequences.}

	\rtwo{\emph{Screening of compliance.} Once trained, the surrogates evaluate all twelve load-based indices in 65\,$\mu$s\rthree{ per scenario (in batches)} and classify compliance\rthree{ with the 3\,h/yr and 0.1\,day/yr standards} with a balanced accuracy of 97--99\%. With the conservative margin, at most 0.5\% of non-compliant systems are passed while 72--89\% of compliant systems are recognised (Table~\ref{tab:compliance}). A planner can therefore screen large scenario sets, for example in capacity-expansion or sensitivity studies, and confirm only the borderline scenarios with a COPT evaluation or a chronological simulation.}

	\rtwo{\emph{Accreditation of storage.}} \rev{The \rthree{adequacy contribution} of a battery cannot be quoted without its dispatch rule and the index used\rtwo{. Near the standard, load-based rules, which a COPT evaluates exactly, credit a battery with 6--62\% of the LOLH reduction it achieves when it is dispatched against realised shortfalls, and the daily-peak LOLE overstates the reduction in shortfall days under daily foresight. This agrees with single-system studies of storage dispatch}~\rthree{\cite{stephen2022storage,gonzato2023,evans2019}}\rtwo{ and extends them to 4000 systems, in which the relative effect also depends on how adequate the system is~\cite{dratsas2025}. Studies that accredit storage with a COPT should therefore state the dispatch assumption and, where possible, bound the result with an outage-aware simulation.}}

	\rtwo{\emph{Design of surrogates.} The storage features matter to the surrogate as much as storage matters to adequacy:} \rev{the 8-feature model suffices only under greedy dispatch}\rtwo{, whereas omitting the storage features roughly doubles the error under daily foresight and outage-aware dispatch. A trained surrogate is specific to the fleet and load shape of its training data, but the method transfers: retraining with the same features restores the accuracy.}

	\rtwo{\emph{Interpretation.}} For ML practitioners, enforcing parametric consistency, specifically recomputing wind features after drought adjustment, is a necessary condition for reliable adequacy surrogates\rtwo{: an inconsistent capacity factor leaves the accuracy almost unchanged but removes the strongest wind feature from the attribution}\rev{. \rtwo{A}ttributions should be grouped where features are related\rtwo{, computed with coalitions that describe possible systems,} given with intervals and checked against exact sensitivities}.

	\subsection{Limitations and Future Work}

	The load data come from a single \rev{system} and year\rthree{, and the wind model is single-area}, which may affect the feature rankings, particularly \textit{WindSD}, in regions with different seasonal wind-demand patterns\rev{; wind is independent of the load hour, all turbines share a reference speed apart from the multi-turbine spread, and the spatial spread, outage rates, battery repair time and wind autocorrelation are assumptions}. \rtwo{Generator, wind and battery outages are independent; outages correlated through cold weather, as in the events of Section~\ref{sec:intro}, would increase the indices and are not represented.} The model also assumes no transmission constraints anywhere in the system, so it cannot reflect situations where congestion prevents wind or storage in one region from helping loads in another.
	\rev{The four dispatch rules do not cover market-based dispatch or several coordinated stores, and the storage results apply to a single battery of 50--600\,MW and 1--6\,h. The surrogate does not transfer to other fleets or load shapes without retraining.} \rtwo{The outage-aware targets carry Monte Carlo noise and have fewer training scenarios; LOLD is obtained from the simulation but no surrogate is trained for it, and the coupled replay was run on the 1000 chronological test scenarios only.}
	Future work should \rev{add descriptors of capacity dispersion and load shape, train across systems}, extend the
	feature set to include solar PV with Beta-distributed
	irradiance, introduce a two-area network with tie-line
	capacity, and compare \rev{gradient boosting} \rthree{with} attention-based
	tabular models such as TabNet and \rthree{with} physics-informed
	neural networks on the same dataset.

	\section{Conclusion}
	\label{sec:conclusion}

	This paper developed \rev{gradient-boosted surrogates} for rapid prediction of \rev{LOLH, LOLE} and EENS in wind-integrated power systems with BESS, trained on 10000 stochastically generated scenarios with enforced parametric consistency\rev{, evaluated without storage and under three load-based dispatch rules, with 4000 \rtwo{further} scenarios simulated chronologically under outage-aware dispatch}. The surrogate achieves $R^2\rev{\ge0.990}$ for \rev{the load-based} targets \rev{with a median error of 5--8\%, classifies compliance with \red{the 3\,h/yr and 0.1\,day/yr} standards with a balanced accuracy of 97--99\%, and operates \rtwo{536 times faster than complete COPT scenarios and $3.7\times10^6$ times faster than chronological evaluation when scenarios are evaluated in batches}. Near the standard, storage reduces LOLH by 4\%, 21\%, 44\% and 71\% under greedy, risk-aware, daily-foresight and outage-aware dispatch\rtwo{, a result that changes by less than one percentage point when battery outages are allowed to alter the schedule,} and \rthree{the storage} features carry \rthree{1--18\%} of the attribution, which agrees on average with exact sensitivities. \rtwo{\rthree{Inconsistent wind features distort the attribution; either inconsistency alone leaves the accuracy almost unchanged, but together they raise the error in drought scenarios by a factor of 4.3.}} The surrogate generalises across wind conditions but must be retrained for a different fleet or load shape. {For planning practice, the adequacy value of a battery should be reported together with its dispatch rule and the index used. Physically consistent surrogates can make probabilistic adequacy assessment fast enough to screen large sets of planning scenarios, leaving detailed COPT or chronological evaluation for the borderline cases.}}

%
%

	\begingroup
	\setstretch{1.1}                      
	\setlength{\bibsep}{3pt plus 0.5pt}   
	\footnotesize                         
	\bibliographystyle{ieeetr}
	\bibliography{reference_r2}
	\endgroup

\end{document}